\documentclass[aps,pra,reprint,longbibliography,superscriptaddress,floatfix]{revtex4-2}

\usepackage[utf8]{inputenc}

\usepackage{amsmath}
\usepackage{amssymb}
\usepackage{amsthm}
\usepackage{graphicx}
\usepackage{float}
\usepackage{tikz}
\usetikzlibrary{arrows.meta,positioning}
\usepackage{quantikz}
\usepackage{booktabs}
\usepackage{xcolor}
\usepackage{hyperref}

\hypersetup{
    colorlinks,
    linkcolor={blue!50!black},
    citecolor={blue!50!black},
    urlcolor={blue!70!black}
}

\usepackage{capt-of}
\usepackage{afterpage}
\newcommand{\Title}{Resource-efficient quantum simulation of
  \texorpdfstring{$(2+1)$-dimensional $\mathbb{Z}_d$}{(2+1)-dimensional Zd}
  lattice gauge theory using qudits}

\newcommand{\PREP}{\operatorname{PREP}}

\newcommand{\CSUM}{\operatorname{CSUM}}

\newcommand{\sci}[2]{#1\times10^{#2}}

\newtheorem{proposition}{Proposition}
\newtheorem{lemma}[proposition]{Lemma}

\newtheorem{corollary}[proposition]{Corollary}

\usetikzlibrary{calc,decorations.markings,decorations.pathreplacing}

\definecolor{fgInk}{gray}{0.12}
\definecolor{fgMuted}{gray}{0.46}
\definecolor{fgTint}{RGB}{233,238,243}

\newcommand{\qdrule}{0.55pt}   
\newcommand{\qdwire}{0.45pt}   
\newcommand{\qdbox}{5.0mm}     
\newcommand{\qdfigfont}{\small}

\tikzcdset{
  row sep/normal=0.40cm,
  column sep/normal=0.38cm,
  arrows/.append style={line width=\qdwire, draw=fgInk},
  every cell/.append style={line width=\qdwire},
}

\tikzset{
  operator/.append style={
    draw=fgInk, line width=\qdrule, fill=white,
    inner xsep=2.6pt, inner ysep=2.2pt,
    minimum height=\qdbox, minimum width=\qdbox,
  },
  circle phase/.append style={
    fill=fgInk, draw=fgInk, minimum size=1.9mm,
  },
  rrectangle phase/.append style={fill=fgInk, draw=fgInk},
  meter/.append style={
    draw=fgInk, line width=\qdrule,
    minimum width=6.4mm, minimum height=\qdbox,
  },
  qd meterlabel/.style={font=\scriptsize, label distance=-2.6pt},
  qd sum/.style={
    minimum width=\qdbox, minimum height=\qdbox, inner sep=0pt,
  },
  qd affine/.style={fill=fgTint, inner xsep=3.4pt},
}

\newcommand{\qsum}{\gate[style={qd sum}]{{+}}}
\newcommand{\qaff}[1]{\gate[style={qd affine}]{#1}}
\newcommand{\qmeasF}{\meter[label style={qd meterlabel}]{F}}

\tikzset{
  qd tree/.style={
    level distance=15mm,
    edge from parent/.style={
      draw=fgInk, line width=\qdwire,
      -{Latex[length=1.5mm,width=1.15mm]},
    },
  },
  qd node/.style={
    draw=fgInk, line width=\qdrule, fill=white, solid,
    inner xsep=2.6pt, inner ysep=2.2pt,
    align=center, font=\scriptsize,
  },
  qd node tint/.style={qd node, fill=fgTint},
  qd switch/.style={dash pattern=on 1.5pt off 1.2pt},
  qd elabel/.style={font=\scriptsize, text=fgMuted, fill=white, inner sep=1.4pt},
  qd leveltag/.style={font=\scriptsize, text=fgMuted, anchor=base east},
}

\tikzset{
  qd site/.style={circle, fill=fgInk, draw=fgInk, inner sep=0pt,
                  minimum size=2.6pt},
  qd midarrow/.style={
    decoration={markings,
      mark=at position 0.57 with {\arrow{Latex[length=2.2mm,width=1.7mm]}}},
    postaction={decorate},
  },
  qd link/.style={draw=fgInk, line width=1.1pt, qd midarrow},
  qd link weak/.style={draw=fgMuted, line width=0.55pt, qd midarrow},
  qd linklabel/.style={font=\qdfigfont, inner sep=4.5pt},
  qd sitelabel/.style={font=\qdfigfont, inner sep=4pt},
  qd loop/.style={draw=fgMuted, line width=0.5pt,
                  -{Latex[length=1.7mm,width=1.3mm]}},
}

\makeatletter
\def\frontmatter@abstractheading{}
\def\frontmatter@abstract@produce{%
  \par
  \addvspace{\frontmatter@preabstractspace}%
  \begingroup
    \prep@absbox
    \unvbox\absbox
    \post@absbox
  \endgroup
  \@ifx{\@empty\mini@notes}{}{\mini@notes\par}%
  \addvspace\frontmatter@postabstractspace
}
\makeatother

\begin{document}
\sloppy

\title{\Title}

\author{Samuel Godwood}
\email{s.godwood@liverpool.ac.uk}
\affiliation{Department of Physics, University of Liverpool, Liverpool, L69 7ZL, United Kingdom}

\author{Do\u{g}a Murat K\"{u}rk\c{c}\"{u}o\u{g}lu}
\affiliation{Fermi National Accelerator Laboratory, Batavia, Illinois 60510, USA}

\author{Gabriel N. Perdue}
\affiliation{Fermi National Accelerator Laboratory, Batavia, Illinois 60510, USA}

\author{Alessandro Roggero}
\affiliation{Dipartimento di Fisica, University of Trento, Via Sommarive 14, I-38123 Povo, Trento, Italy}
\affiliation{INFN-TIFPA Trento Institute of Fundamental Physics and Applications, Via Sommarive 14, I-38123 Povo, Trento, Italy}

\begin{abstract}
Qudits provide a natural representation of local Hilbert spaces of dimension $d>2$, but whether they offer a fault-tolerant resource advantage over qubit encodings remains an open question.
We investigate this question for $(2+1)$-dimensional $\mathbb{Z}_d$ lattice gauge theories with odd prime $d$ by constructing qudit and qubit block encodings and comparing their resource costs through qubitization and quantum signal processing (QSP).
For a lattice with $N_\square$ plaquettes, our qudit construction requires $\Theta(N_\square)$ qudit Toffoli gates per controlled walk-operator query, with no leading dependence on $d$, compared with $\Theta(N_\square \log d)$ Toffoli gates for our qubit construction.
Both constructions encode the same operator $A=-H/\lambda$ with the same normalisation $\lambda$, ensuring that a fixed QSP prescription requires the same number of controlled walk-operator queries.
The per-query resource separation therefore carries over to real-time evolution, yielding a qubit-to-qudit non-Clifford cost ratio that grows as $\Theta(\log d)$ at fixed lattice size.
We extend the analysis to gauge fields coupled to fixed-length Higgs matter and find that the same asymptotic separation persists.
Under our compilation and rotation-synthesis models, at $N_\square=1024$ the qubit-to-qudit non-Clifford cost ratios are $17.9$ for $d=3$ and $29.2$ for $d=5$ in the pure-gauge case, and $12.9$ and $20.1$, respectively, with Higgs matter.
These findings highlight the potential of qudits to reduce non-Clifford costs in fault-tolerant quantum simulation.
\end{abstract}

\maketitle


\section{Introduction}
\label{sec:intro}

Real-time dynamics of lattice gauge theories are a natural application of quantum simulation.
Classical Monte Carlo methods are highly successful for many equilibrium observables,
but do not in general provide direct access to real-time evolution \cite{zohar2022review},
while tensor-network approaches become increasingly difficult
as the spatial dimension and entanglement of the state increase \cite{banuls2020review, Magnifico:2024eiy}.
Quantum computers provide a complementary approach in which real-time unitary dynamics are implemented directly as quantum circuits.
For lattice gauge theories,
this is particularly relevant to dynamical phenomena for which long coherent evolutions are required.
Such circuits ultimately motivate fault-tolerance,
where costly resources can differ substantially from those in noisy near-term circuits \cite{Daley2022PracticalQuantumAdvantage,Preskill2018NISQ}.

In stabilizer-code architectures, 
Clifford operations admit comparatively inexpensive fault-tolerant implementations, 
but universal computation also requires non-Clifford operations, 
which can be implemented through magic-state distillation and injection \cite{1812.01238,1205.3104,1406.3055}.
The production and consumption of these resource states can constitute a substantial part of the fault-tolerant overhead \cite{OGormanCampbell2017MagicFactories,CampbellTerhalVuillot2017Roads}.
It is therefore useful to compare algorithms in terms of their non-Clifford complexity together with the size of the logical register,
rather than counting all logical gates equally.

There is substantial motivation for using qudits on noisy near-term hardware \cite{Ringbauer2022UniversalQudit,GonzalezCuadra2022HardwareEfficient}.
Many physical systems relevant to quantum simulation have local Hilbert spaces with dimension larger than two \cite{Sawaya2020ResourceEfficient},
while the underlying hardware of several quantum-computing platforms is itself multilevel \cite{Ringbauer2022UniversalQudit,Goss2022QutritGates,Chi2022ProgrammableQudit}.
Representing such a degree of freedom directly in a $d$-level system can reduce the number of information carriers
and, for suitable encodings,
the number and depth of entangling operations relative to a qubit implementation \cite{Wang:2020ife,Nikolaeva2024EfficientQudits,GonzalezCuadra2022HardwareEfficient}.
This has motivated qudit constructions for quantum simulation
\cite{Sawaya2020ResourceEfficient,Gustafson2021QuditScalarQED,Gustafson:2022xlj,%
GonzalezCuadra2022HardwareEfficient,Kruckenhauser2023RydbergQuditSimulation,Zache2023FermionQuditLGT,
Zache2023QDeformedLGT,Popov2024QuditLGT,Calajo2024IonQuditLGT,Illa2024Qu8itsLQCD,
Jiang2025QuditSU2Cube}
and has been demonstrated experimentally for lattice gauge theories \cite{Meth2025QuditLGT}.
These demonstrations do not by themselves determine
whether the same representation remains advantageous after compilation into a fault-tolerant gate set.

A $d$-dimensional local degree of freedom may be stored either in one $d$-level qudit or in $m_q=\lceil\log_2 d\rceil$ qubits,
but the smaller number of logical qudits in the qudit representation does not imply fewer non-Clifford operations.
Ref.~\cite{godwood2026diagonal} compared these representations for diagonal quadratic operators,
exemplified by the $\phi_x^2$ term of a uniformly discretised real scalar field.
Within the models studied there,
a qubit encoding is asymptotically cheaper in $d$ for both Trotter-step and block-encodings,
with qudit advantages restricted to finite-$d$ constant-factor regimes.
Whether the direct qudit representation is advantageous at the fault-tolerant level
therefore depends on the operators that must be implemented,
and not only on the dimension of the Hilbert space being represented.
More generally, the resource cost of simulating a lattice gauge theory can depend strongly on the chosen representation and formulation~\cite{Davoudi2023generalquantum, gustafson2026primitivequantumgatessu3}.

We first study this question for pure $\mathbb Z_d$ lattice gauge theory in two spatial dimensions,
taking $d$ to be an odd prime \cite{PhysRevD.19.3715,kogut1979introduction}.
We consider a periodic $L\times L$ square lattice, where each elementary square bounded by four links is called a plaquette, 
and denote the total number of plaquettes by $N_\square=L^2$.
The model provides a tractable setting for an explicit end-to-end resource analysis while retaining nontrivial gauge dynamics,
and the theory approaches compact $U(1)$ lattice gauge theory in the large-$d$ limit \cite{PhysRevD.19.3715, bhanot1980phase}.
The relevant property motivating the resource comparison is that the Hamiltonian terms themselves,
being products of the phase and shift operators $Z$ and $X$,
are generalised-Pauli operations and hence Clifford operations on the qudit registers.
Their direct application therefore does not require arithmetic whose width grows with $d$.
This lets us test whether the local structural simplification remains under a block encoding and qubitization,
for which explicit lattice-gauge-theory resource estimates already exist~\cite{PRXQuantum.5.040347,Anderson2025solvinglatticegauge}.
For a recent review of quantum algorithms and resource estimates for lattice gauge theories,
see Ref.~\cite{Davoudi:2026ghz}.

That local simplification does not by itself establish an end-to-end resource advantage for qudits.
Qubitization requires controlled queries and a reflection about a prepared index state~\cite{low2019qubitization,low2017qsp}.
The cost of these operations could in principle be large enough
that a saving at the block-encoding stage does not persist through the complete simulation.
We therefore construct qudit and qubit block encodings of the same $\mathbb{Z}_d$ Hamiltonian under the same LCU decomposition and normalisation,
and compare their resource costs through the controlled qubitization walk and the complete QSP sequence.

At the block-encoding level,
the qudit LCU construction for the full lattice Hamiltonian has non-Clifford cost scaling as $\Theta(N_\square)$ qudit Toffolis,
with no dependence on $d$.
The plaquette index is stored in $b=\log_2 N_\square$ binary-valued qudits,
such that on $\operatorname{span}\{|0\rangle,|1\rangle\}$,
qudit multiplication reproduces logical AND.
This allows the unary-iteration construction of Ref.~\cite{babbush2018encoding} to be implemented
using qudit Toffolis, Clifford operations, and Fourier-basis measurement-based uncomputation with Clifford feed-forward~\cite{gidney2018halving}.
We also construct a qubit block encoding of the same Hamiltonian with the same LCU weights and normalisation.
In this case,
each $d$-level link is represented by an $m_q=\lceil\log_2 d\rceil$-qubit register,
and implementing the corresponding generalised-Pauli operations requires $m_q$-bit arithmetic.
The resulting qubit block-encoding cost scales as $\Theta(N_\square\log d)$ Toffolis.

This same asymptotic separation holds after including qubitization and QSP.
Since the two block encodings realise the same operator $A=-H/\lambda$ with the same normalisation $\lambda$,
any given QSP approximation requires the same number of controlled walk-operator queries $q_W$ in both constructions.
The additional controlled-walk circuit is subleading in $N_\square$,
consistent with the structure of qubit-based qubitization resource estimates~\cite{babbush2018encoding,lee2021thc}.
Consequently, a controlled walk-operator query has $\Theta(N_\square)$ qudit non-Clifford complexity and $\Theta(N_\square\log d)$ qubit complexity,
so at fixed lattice size the qubit-to-qudit cost ratio grows as $\Theta(\log d)$.
For $N_\square=1024$,
the qubit-to-qutrit synthesised non-Clifford cost ratio for the complete $d=3$ evolution is $17.9$.
For the case of $d>3$,
we specify a qudit-Toffoli compilation and rotation-synthesis model in Sec.~\ref{sec:setup},
and we find,
for example, that the corresponding qubit-to-qudit cost ratio is $29.2$ at $d=5$.

To determine whether this separation is specific to the pure-gauge theory,
we extend the construction to fixed-length Higgs matter.
We add one fixed-length Higgs matter degree of freedom per site~\cite{FradkinShenker1979,Nyhegn2021},
whose onsite and gauge-covariant hopping terms are again generalised-Pauli strings.
The same primitives introduced in the pure-gauge case therefore apply,
retaining the $\Theta(N_\square)$ versus $\Theta(N_\square\log d)$ separation.
The resulting ratios at $N_\square=1024$ are $12.9\times$ for $d=3$ and $20.1\times$ for $d=5$.

The remainder of the paper is organised as follows.
Section~\ref{sec:setup} defines the pure-gauge $\mathbb Z_d$ Hamiltonian, the logical cost model, and block-encoding and QSP conventions,
and Sec.~\ref{sec:primitives} gives the qudit circuit primitives which will be used throughout the constructions.
Sections~\ref{sec:qudit-be} and \ref{sec:qubit-baseline} construct the qudit and qubit block encodings, respectively.
Section~\ref{sec:time-evolution} constructs the controlled qubitization walk and its QSP implementation,
Sec.~\ref{sec:higgs-matter} gives the fixed-length Higgs-matter extension,
and then Sec.~\ref{sec:comparison} gives the end-to-end resource comparison.
Finally, we conclude in Sec.~\ref{sec:conclusion}.

\section{Model and cost conventions}
\label{sec:setup}

We consider an odd prime $d>2$ and a periodic $L\times L$ square lattice with $L=2^m$,
such that there are $N_{\square}=L^2=2^{2m}$ plaquettes and $2N_{\square}$ oriented links.
Each link carries a $d$-level qudit acted on by the generalised Pauli (Weyl) shift and phase operators $X$ and $Z$ \cite{Wang:2020ife}
\begin{align}
 X|j\rangle&=|j+1\rangle,& Z|j\rangle&=\omega^j|j\rangle,\nonumber\\
 \omega&=e^{2\pi i/d},& ZX&=\omega XZ,
\label{eq:weyl}
\end{align}
with arithmetic modulo $d$.
The pure gauge Hamiltonian is~\cite{PhysRevD.19.3715}
\begin{equation}
\label{eq:H}
 H=-\Gamma\sum_{x,\mu=1,2}(X_{x,\mu}+X_{x,\mu}^{\dagger})
   -K\sum_x(B_x+B_x^{\dagger}),
\end{equation}
where the plaquette (magnetic) operator with lower-left corner $x$ is
\begin{equation}
\label{eq:plaquette}
 B_x=Z_{x,1}Z_{x+\hat1,2}Z_{x+\hat2,1}^{\dagger}Z_{x,2}^{\dagger}.
\end{equation}
We take $\Gamma,K\geq 0$ throughout.
Gauge transformations are generated at each site by $A_x=X_{x,1}X_{x,2}X_{x-\hat1,1}^{\dagger}X_{x-\hat2,2}^{\dagger}$.
Since every term in Eq.~\eqref{eq:H} commutes with every $A_x$,
the dynamics preserve each Gauss-law sector.
For a general background and discussion of $\mathbb Z_d$ lattice gauge theory, 
we refer the reader to Refs.~\cite{PhysRevD.19.3715,kogut1979introduction,  bhanot1980phase}.

\subsection{Gate set, cost model, and notation}
Throughout, we treat Clifford operations as free.
Therefore in order to compare the two encodings,
we must specify the non-Clifford operations used.
At the structural circuit level, on the qubit side we count Toffolis and single-qubit rotations.
The elementary non-Clifford is the $T=\operatorname{diag}(1,e^{i\pi/4})$ gate~\cite{jones2013toffoli}.
We use the convention of four $T$ gates per Toffoli~\cite{jones2013toffoli},
and temporary logical ANDs likewise cost four $T$ gates to compute
and can be erased at zero $T$ cost by measurement-based uncomputation~\cite{gidney2018halving}.
For the single-qubit rotations,
we use the maximum-cost Clifford+$T$ mixed-fallback fit of Ref.~\cite{kliuchnikov2023shorter},
\begin{equation}
\label{eq:rotation-fit}
C_R^{\rm qb}(\epsilon)
=0.57\log_2(1/\epsilon)+8.83 .
\end{equation}

On the qudit side we use the generalised Toffoli,
\begin{equation}
 CCX_d|a,b,t\rangle=|a,b,t+ab\rangle,
\label{eq:ccxd}
\end{equation}
which we call the qudit Toffoli from here on,
and is Clifford-equivalent to $CCZ_d|a,b,t\rangle=\omega^{abt}|a,b,t\rangle$.
We use embedded single-qudit rotations
\begin{equation}
R_{\alpha}^{(j,k)}(\theta)
=
\exp\!\left[-\frac{i\theta}{2}\sigma_{\alpha}^{(j,k)}\right],
\qquad
\alpha\in\{x,y,z\},
\end{equation}
which act as the corresponding $SU(2)$ rotation on $\operatorname{span}\{|j\rangle,|k\rangle\}$
and as the identity elsewhere.
Along with the generalised Clifford group,
the qudit Toffoli and the embedded rotations form a universal gate set for qudit quantum computation~\cite{heyfron2019qudit,bocharov2015ternary,gustafson2025qutrit}.
For the sake of convenience,
we define the following qudit Clifford operations used throughout
\begin{align}
 F|j\rangle&=d^{-1/2}\sum_{k}\omega^{jk}|k\rangle,\nonumber\\
 \CSUM_{a\to b}|a,b\rangle&=|a,b+a\rangle,\nonumber\\
 CZ_{a,b}|a,b\rangle&=\omega^{ab}|a,b\rangle,\nonumber\\
 A_{\alpha,\beta}|q\rangle&=|\alpha q+\beta\rangle\quad(\alpha\ne0).
\label{eq:qudit-cliffords}
\end{align}

For qutrits ($d=3$), we use the single-qutrit gates $P_9=\operatorname{diag}(e^{-2\pi i/9},1,e^{2\pi i/9})$~\cite{bocharov2015ternary}
and the metaplectic gate $R_{\rm met}=\operatorname{diag}(1,1,-1)$~\cite{Glaudell:2022vvu,gustafson2025qutrit}.
The gate $CCZ_3|a,b,t\rangle=\omega^{abt}|a,b,t\rangle$,
which is Clifford-equivalent to the qutrit Toffoli,
can be implemented using four $P_9$ gates~\cite{bocharov2015ternary}.
For the embedded $SU(2)$ rotations,
Ref.~\cite{gustafson2025qutrit} gives the empirical exhaustive-search fit
\begin{equation}
\label{eq:qutrit-rotation-fit}
C_R^{\rm qt}(\epsilon)
=2.193+8.621\log_{10}(1/\epsilon),
\end{equation}
for the average $R_{\rm met}$-count.
We use this as the synthesis proxy for the embedded qutrit rotations appearing in our circuits.

For prime $d>3$, we use the qudit $M$ gates $M^k=\sum_{j\in\mathbb F_d}\omega^{k j^3}|j\rangle\langle j|$~\cite{heyfron2019qudit}.
A $CCZ_d$ compiles into four $M$ gates~\cite{heyfron2019qudit}.
No comparable compiled synthesis fit is currently available for arbitrary embedded rotations at prime $d>3$,
so we define $C_R^{\rm qd}$ as the embedded-qudit rotation synthesis proxy
and set $C_R^{\rm qd}(\epsilon)=C_R^{\rm qb}(\epsilon)$ in the main text.

For $d=3$,
the numerical comparison converts these structural circuit counts to synthesised single-qubit/qutrit non-Clifford gates,
with one $T$, $P_9$, or $R_{\rm met}$ gate counted as one unit on the corresponding side.
For prime $d>3$,
the numerical comparison uses Toffolis,
with one qubit or qudit Toffoli as one corresponding unit.
We note that these are simplified accounting conventions in order to give a clear comparison of the two constructions,
and not physical equivalences between the respective non-Clifford resources.

If $N_R$ such rotations share a total synthesis budget $\epsilon_R$,
then for the prime-$d>3$, each rotation costs
\begin{equation}
\label{eq:wR}
\begin{aligned}
w_R^{\rm qb}(N_R,\epsilon_R)
&=\frac{1}{4}\left\lceil
C_R^{\rm qb}\left(\frac{\epsilon_R}{N_R}\right)
\right\rceil,\\[-2pt]
w_R^{\rm qd}(N_R,\epsilon_R)
&=\frac{1}{4}\left\lceil
C_R^{\rm qd}\left(\frac{\epsilon_R}{N_R}\right)
\right\rceil
\end{aligned}
\end{equation}
Toffolis.

For clarity,
we write $b=\log_2N_{\square}$ for the number of binary digits needed to represent a plaquette on an $N_\square$-plaquette lattice,
and $m_q=\lceil\log_2d\rceil$ for the number of qubits needed to hold one $d$-valued link,
as in Sec.~\ref{sec:intro}.
We also use the Fourier-measurement convention
\begin{equation}
 |\widehat\kappa\rangle=F^\dagger|\kappa\rangle
 =d^{-1/2}\sum_{y\in\mathbb F_d}\omega^{-\kappa y}|y\rangle,
\label{eq:fourier-measurement}
\end{equation}
such that measuring a register holding $y$ in the Fourier basis with outcome $\kappa$ leaves a residual phase $\omega^{\kappa y}$.
$C_X^\eta$ denotes the Toffoli cost of circuit component $X$,
while $R_X^\eta$ denotes the number of arbitrary rotations appearing in $X$.
Further, $n_X^\nu$ denotes the number of qudits or qubits in the register.


\subsection{Qubitization and QSP convention}
\label{sec:qsp-convention}

Both constructions use LCU~\cite{childs2012lcu},
where a pair of oracles act on an index register and a system register.
Writing $-H=\sum_\ell\alpha_\ell U_\ell$ with unitary $U_\ell$ and $\lambda=\sum_\ell\alpha_\ell$,
the PREPARE oracle $\PREP$ loads the normalised coefficients onto the index register
and the SELECT oracle $S$ applies the corresponding indexed word,
i.e.,
\begin{equation}
 \PREP|0\rangle=\lambda^{-1/2}\sum_{\ell}\sqrt{\alpha_\ell}\,|\ell\rangle,
 \qquad
 S=\sum_\ell|\ell\rangle\langle\ell|\otimes U_\ell .
\label{eq:lcu}
\end{equation}
Equivalently, on an index-register basis state and an arbitrary system state,
\begin{equation}
 S|\ell\rangle|\psi\rangle
 =|\ell\rangle U_\ell|\psi\rangle.
\end{equation}
The block-encoding unitary is thus the  conjugation
\begin{equation}
\label{eq:be-unitary}
 U=(\PREP^{\dagger}\otimes I)\,S\,(\PREP\otimes I),
\end{equation}
and projecting the index register onto $|0\rangle$ returns the normalised Hamiltonian,
\begin{equation}
\label{eq:be-projected}
 (\langle0|\otimes I)\,U\,(|0\rangle\otimes I)=-\frac{H}{\lambda}.
\end{equation}
In Eq.~\eqref{eq:H},
all six terms per plaquette carry the same overall minus sign,
so we take $U_\ell$ to be unsigned,
such that the operator block encoded by Eq.~\eqref{eq:be-projected} is
\begin{equation}
\label{eq:A-lambda}
 A=-\frac{H}{\lambda},\qquad
 \lambda=N_{\square}(4\Gamma+2K).
\end{equation}
Because $e^{-iHt}=e^{i\lambda tA}$,
the overall sign is absorbed into the QSP phases rather than into the block encoding.
The qudit and qubit constructions we build will encode the same $A$ with the same $\lambda$.

Real-time evolution is obtained from the block encoding using qubitization and QSP~\cite{low2019qubitization,gilyen2019qsvt,martyn2021grand}.
Once the SELECT oracle is a Hermitian involution,
the resulting Hermitian block-encoding query $U$ can be combined with a reflection about the prepared index state to form the qubitization walk
\begin{equation}
W=\mathcal R U,
\qquad
\mathcal R=2\Pi_0-I,
\qquad
\Pi_0=|0_{\mathrm{idx}}\rangle\langle0_{\mathrm{idx}}|\otimes I.
\end{equation}
For an eigenvalue $a_j$ of $A$,
the corresponding invariant two-dimensional subspace is rotated by an angle $\theta_j=\arccos a_j$.
QSP applies a sequence of phased controlled walks,
interleaving single-ancilla rotations with controlled applications of $W$,
so that the resulting ancilla block implements a polynomial approximation to $e^{i\lambda t A}$,
where
\begin{equation}
\label{eq:tau}
\tau=\lambda|t| .
\end{equation}

We let $c_{\mathrm{QSP}}$ denote the single QSP ancilla,
and write $P_\pm=|\pm\rangle\langle\pm|_{c_{\mathrm{QSP}}}$ for the projectors onto the ancilla $|\pm\rangle$ states,
with $R_z(a)=e^{-ia\sigma_{z,c_{\mathrm{QSP}}}/2}$,
where $\sigma_{z,c_{\mathrm{QSP}}}$ denotes the Pauli $Z$ on the binary ancilla subspace (the embedded $\sigma_z^{(0,1)}$ for a qudit ancilla).
We thus write the phased controlled-walk layer~\cite{low2019qubitization} as
\begin{equation}
 V_0=P_+\otimes I+P_-\otimes iW,
 \quad
 V_\phi=(R_z(\phi)\otimes I)V_0(R_z(-\phi)\otimes I),
\label{eq:controlled-walk}
\end{equation}
so that one $V_\phi$, or one $V_\phi^{\dagger}$, contains one controlled application of $W$ or $W^{\dagger}$
together with two phase rotations.
The phase list is read in chronological order,
with layer $j$ equal to $V_{\phi_j}$ for odd $j$
and to $V^{\dagger}_{\phi_j+\pi}$ for even $j$;
an odd layer therefore controls identity versus $iW$
and an even layer uses its adjoint.
We write $q_W$ for the number of layers.

The convention in Eq.~\eqref{eq:controlled-walk} is written in the $|\pm\rangle_{c_{\mathrm{QSP}}}$ basis,
whereas the circuits below use computational-basis controls.
Let $\mathcal B_{c_{\mathrm{QSP}}}$ map $|0\rangle\mapsto|+\rangle$ and $|1\rangle\mapsto|-\rangle$.
For a qubit control,
$\mathcal B_{c_{\mathrm{QSP}}}$ is a Hadamard,
for a binary-valued qudit (whose state is restricted to $\operatorname{span}\{|0\rangle,|1\rangle\}$),
we use $\mathcal B_{c_{\mathrm{QSP}}}=A_{1-q}R_Y^{(0,1)}(\pi/2),$
where $A_{1-q}:q\mapsto 1-q$ is a Clifford permutation.
Under this change of basis,
$P_\pm$ become the computational-basis projectors
and $R_z(\phi)$ becomes $R_x(\phi)$,
giving
\begin{equation}
\label{eq:conjugated-layer}
\begin{split}
\mathcal B_{c_{\mathrm{QSP}}}^\dagger V_\phi \mathcal B_{c_{\mathrm{QSP}}}
=&\bigl(R_x(\phi)\otimes I\bigr)
\Bigl[|0\rangle\langle0|\otimes I
+|1\rangle\langle1|\otimes iW\Bigr]\\
&\quad\times\bigl(R_x(-\phi)\otimes I\bigr).
\end{split}
\end{equation}
The same outer conjugation applies to $V_\phi^\dagger$.
Across the full QSP sequence,
the intermediate basis changes therefore cancel,
leaving only the endpoint factors $\mathcal B_{c_{\mathrm{QSP}}}^\dagger$ and $\mathcal B_{c_{\mathrm{QSP}}}$.
We therefore use Eq.~\eqref{eq:conjugated-layer} throughout
and write $\mathcal C_{c_{\mathrm{QSP}}}(W)$, or $\mathcal C_{c_{\mathrm{QSP}}}(W^\dagger)$, for the computational-basis controlled walk.
Replacing $R_z$ by $R_x$ does not change the number of arbitrary single-ancilla rotations.
The factor $\pm i$ is $\operatorname{diag}(1,\pm i)_{c_{\mathrm{QSP}}}$
and can be combined with a neighbouring arbitrary ancilla rotation,
so it does not increase the rotation count.

The standard qubitization/QSP complexity is~\cite{low2019qubitization,low2017qsp}
\begin{equation}
\label{eq:qW-asymptotic}
q_W=O\left(\tau+\log(1/\epsilon_{\rm QSP})\right),
\end{equation}
where $\epsilon_{\rm QSP}$ is the target accuracy of the ideal QSP approximation.
For the numerical resource estimates,
 we use the explicit degree bound given in Theorem~4 of Ref.~\cite{spagnoli2026nuclear},
\begin{equation}
\label{eq:qsp-degree}
D=\left\lceil 2\tau+3\ln(6/\epsilon_{\rm QSP})\right\rceil,
\qquad q_W=2D .
\end{equation}
In the convention of Eq.~\eqref{eq:controlled-walk},
a degree-$D$ QSP polynomial requires $D$ forward and $D$ adjoint controlled-walk layers~\cite{low2019qubitization}.
The Hermitian SELECT constructions of Sec.~\ref{sec:hermitian-query} provide the corresponding qubitization walk for both encodings.

Both constructions therefore share the same $\tau$,
and hence the same $q_W$ for any fixed QSP approximation.
We keep $q_W$ arbitrary in the formulas below
and use Eq.~\eqref{eq:qsp-degree} for the numerical estimates.
The common query count largely cancels in the qubit-to-qudit cost ratio, apart from its effect on the rotation-synthesis tolerances.

\section{Reusable qudit circuit constructions}
\label{sec:primitives}

The qudit constructions in Secs.~\ref{sec:qudit-be} and~\ref{sec:time-evolution} repeatedly use a small set of qudit circuit primitives.
For clarity, we collect them here to be referenced in future sections.

\begin{lemma}
\label{lem:temporary-product}
Let $A$ and $B$ be qudit registers with computational basis labelled by $a,b\in\mathbb F_d$,
and let $t$ be a work qudit initialised in $|0\rangle$
and required to be reset to $|0\rangle$ at the end.
Let $\{W_u\}_{u\in\mathbb F_d}$ be unitaries on a target register $L$,
and suppose that the operator
\begin{equation}
    W
    =
    \sum_{u\in\mathbb F_d}
    |u\rangle\!\langle u|_t\otimes W_u
\end{equation}
is Clifford.
Then the operator
\begin{equation}
    \widetilde W
    =
    \sum_{a,b\in\mathbb F_d}
    |a,b\rangle\!\langle a,b|_{AB}\otimes W_{ab}
\end{equation}
can be implemented using one qudit Toffoli and otherwise only Clifford operations and Fourier-basis measurement. 
\end{lemma}

\begin{proof}
 For arbitrary $|\psi\rangle_L$,
\begin{equation}
\begin{aligned}
\label{eq:beW}
|a,b\rangle_{AB}|0\rangle_t|\psi\rangle_L
&\xmapsto{\mathrm{CCX}_d}
|a,b\rangle_{AB}|ab\rangle_t|\psi\rangle_L \\
&\xmapsto{W}
|a,b\rangle_{AB}|ab\rangle_t W_{ab}|\psi\rangle_L .
\end{aligned}
\end{equation}
Thus the qudit Toffoli temporarily places the index $ab$ in $t$,
after which the Clifford operator applies $W_{ab}$.
Now measure $t$ in the Fourier basis which,
using Eq.~\eqref{eq:fourier-measurement},
gives
\begin{equation}
    \langle \kappa|F|ab\rangle
    =
    d^{-1/2}\omega^{\kappa ab},
\end{equation}
so, conditioned on outcome $\kappa$,
the remaining registers are in the unnormalised state
\begin{equation}
    d^{-1/2}\omega^{\kappa ab}
    |a,b\rangle_{AB}W_{ab}|\psi\rangle_L .
\end{equation}
Since
\begin{equation}
    CZ_{AB}|a,b\rangle
    =
    \omega^{ab}|a,b\rangle,
\end{equation}
the Clifford correction $(CZ_{AB})^{-\kappa}$ removes the measurement byproduct.
Since each outcome occurs with probability $1/d$,
independently of $a$ and $b$,
the normalised corrected state is
\begin{equation}
    |a,b\rangle_{AB}W_{ab}|\psi\rangle_L .
\end{equation}
We note in passing that an equivalent controlled operation could have been implemented by applying one more $CCX_d^\dagger$ gate following the two operations in Eq.~\eqref{eq:beW}: in this case the ancilla register $t$ would have been returned to the $\ket{0}_t$ state. With our implementation we avoid the non Clifford cost required by the $CCX_d$ gate.

By linearity, the same transformation holds for an arbitrary superposition of $a$ and $b$.
If the Fourier-basis measurement is implemented by applying $F_t$ followed by computational-basis measurement,
the measured work qudit is reset to $|0\rangle$ by the measurement-conditioned Clifford $X_t^{-\kappa}$.
Alternatively,
under destructive measurement,
the measured qudit may be discarded and a fresh qudit initialised in $|0\rangle$.
\end{proof}

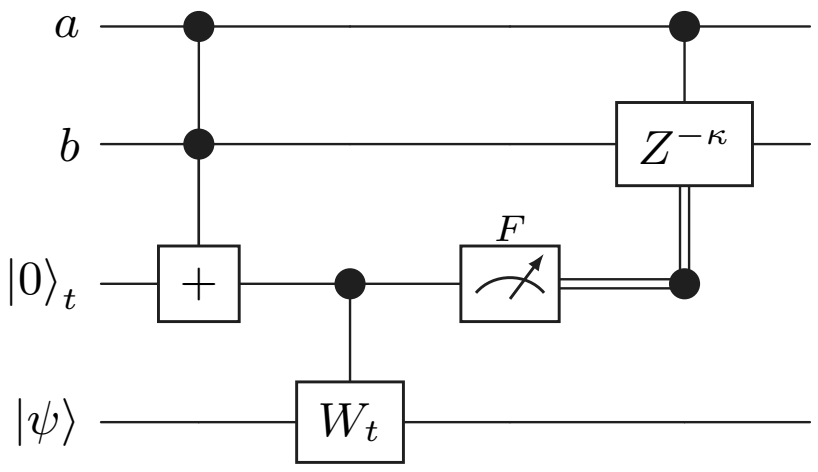
\begin{figure}[tbp]
\centering
\qdfigfont
\begin{quantikz}
  \lstick{$a$}          & \ctrl{2} &            &         & \ctrl{1}           &                 \\
  \lstick{$b$}          & \ctrl{1} &            &         & \gate{Z^{-\kappa}} &                 \\
  \lstick{$\ket{0}_t$}  & \qsum    & \ctrl{1}   & \qmeasF &
        \ctrl[vertical wire=c]{-1}\setwiretype{c}         & \setwiretype{n} \\
  \lstick{$\ket{\psi}$} &          & \gate{W_t} &         &                    &
\end{quantikz}
\caption{\label{fig:temporary-product}
Temporary-product construction of Lemma~\ref{lem:temporary-product} with measurement-based uncomputation.
A qudit Toffoli writes $ab$ into the work qudit $t$,
which controls $W_t$ on the target.
Fourier-basis measurement of $t$ with outcome $\kappa$,
followed by the Clifford correction $(CZ_{a,b})^{-\kappa}$,
erases the temporary product without a second qudit Toffoli.
}
\end{figure}

In the following, we call a qudit binary-valued if its state is guaranteed to lie in $\operatorname{span}\{|0\rangle,|1\rangle\}\subset\mathbb C^d$.
For binary-valued field elements,
multiplication reproduces logical AND, $qq'=q\land q'$,
while the affine permutation $q\mapsto 1-q$ acts as logical NOT.
The latter is a generalised Clifford operation on the full qudit.
We also call a qudit ternary-valued if its state lies in $\operatorname{span}\{|0\rangle,|1\rangle,|2\rangle\}\subset\mathbb C^d$.
Since $d$ is an odd prime,
$2$ is invertible in $\mathbb F_d$ and the following polynomials are well defined for every such $d\geq3$.

\begin{lemma}
\label{lem:complementary-branch}
Let $g\in\mathbb F_d$ be held in a qudit,
let $q$ be binary-valued,
and let $t$ be an ancilla qudit in $|0\rangle$.
One qudit Toffoli,
together with the Clifford update $t\mapsto g-t$,
makes the two values
\begin{equation}
 t=gq \qquad\text{and}\qquad t=g(1-q)
\label{eq:branch-switch}
\end{equation}
available in turn on $t$,
after which $t$ is returned to $|0\rangle$ by a Fourier-basis measurement and a Clifford correction.
\end{lemma}

\begin{proof}
Consider a computational-basis state $|g\rangle|q\rangle|0\rangle_t$,
where $q\in\{0,1\}$.
The qudit Toffoli acts as
\begin{equation}
|g\rangle|q\rangle|0\rangle_t
\longmapsto
|g\rangle|q\rangle|gq\rangle_t .
\end{equation}
Thus $t=g$ on the $q=1$ branch and $t=0$ on the $q=0$ branch.
Once this value has been used,
apply the Clifford transformation $t\mapsto g-t$.
On the same basis state,
\begin{equation}
|g\rangle|q\rangle|gq\rangle_t
\longmapsto
|g\rangle|q\rangle|g-gq\rangle_t
=
|g\rangle|q\rangle|g(1-q)\rangle_t .
\end{equation}
Hence the switch exchanges the two branches:
$t=g$ now occurs when $q=0$,
while $t=0$ occurs when $q=1$.
Temporarily apply the affine Clifford $q\mapsto1-q$ to the binary-valued $q$ register,
so that $t$ holds the product of the currently available $g$ and $q$ registers.
Apply the measurement-based uncomputation procedure of Lemma~\ref{lem:temporary-product},
including its Clifford feed-forward correction, and then reverse the affine Clifford on $q$.
Thus $t$ returns to $|0\rangle$ without another qudit Toffoli, with the original values of $g$ and $q$ restored.
\end{proof}

\begin{lemma}
\label{lem:controlled-negation}
Let $c$ be a binary-valued qudit,
let $r$ be a qudit holding an arbitrary value in $\mathbb F_d$,
and let $a$ be an ancilla qudit initialised in $|0\rangle$.
The controlled negation $ r \longmapsto (1-2c)r$ can be implemented using one qudit Toffoli and otherwise only Clifford operations and measurement-based uncomputation.
\end{lemma}

\begin{proof}
On a computational-basis state,
the qudit Toffoli followed by the Clifford update $r\mapsto r-2a$ gives
\begin{equation}
|c\rangle|r\rangle|0\rangle_a
\longmapsto
|c\rangle|r\rangle|cr\rangle_a
\longmapsto
|c\rangle|(1-2c)r\rangle|cr\rangle_a .
\end{equation}
Thus $r$ is unchanged when $c=0$ and negated when $c=1$.
Write $r_{\rm old}$ for the original value and $r_{\rm new}=(1-2c)r_{\rm old}$ for the value currently held by $r$.
Since $c$ is binary-valued, $c^2=c$, and hence
\begin{equation}
c r_{\rm new}=c(1-2c)r_{\rm old}=-c r_{\rm old},
\end{equation}
while $a$ still contains $c r_{\rm old}=-c r_{\rm new}$.
Fourier-basis measurement of $a$ with outcome $\kappa$ gives the residual phase
$\omega^{\kappa c r_{\rm old}}=\omega^{-\kappa c r_{\rm new}}$.
The Clifford correction $(CZ_{c,r})^{\kappa}$, acting on the current $r$ register holding $r_{\rm new}$,
contributes $\omega^{\kappa c r_{\rm new}}$ and cancels this measurement byproduct.
By Lemma~\ref{lem:temporary-product}, the corrected operation remains coherent on arbitrary superpositions and returns the work qudit to $|0\rangle$.
\end{proof}

\begin{lemma}
\label{lem:type-indicators}
For $\xi\in\{0,1,2\}\subset\mathbb F_d$, the functions
\begin{align}
\label{eq:type-indicators}
 f_0(\xi)&=\tfrac12(\xi-1)(\xi-2),\nonumber\\
 f_1(\xi)&=-\xi(\xi-2),\nonumber\\
 f_2(\xi)&=\tfrac12\xi(\xi-1)
\end{align}
are Kronecker deltas on the subspace, $f_j(\xi)=\delta_{j,\xi}$.
Let $g\in\mathbb F_d$ be held in a further qudit,
and let $u$ and $v$ be clean work qudits.
We can compute $u=g\xi$ and $v=u\xi=g\xi^2$ using two qudit Toffolis.
The values $h_j=g f_j(\xi)$ are then
\begin{equation}
\label{eq:selector-exponents}
 h_0=\tfrac12(v-3u+2g),\qquad
 h_1=2u-v,\qquad
 h_2=\tfrac12(v-u),
\end{equation}
and each $h_j$ can be computed and uncomputed using only Clifford operations on the qudits $(g,u,v)$.
\end{lemma}

\begin{proof}
Consider a computational-basis state
\begin{equation}
|\xi\rangle|g\rangle|0\rangle_u|0\rangle_v.
\end{equation}
A first qudit Toffoli,
controlled by the $g$ and $\xi$ registers,
writes their product into $u$
\begin{equation}
|\xi\rangle|g\rangle|0\rangle_u|0\rangle_v
\longmapsto
|\xi\rangle|g\rangle|g\xi\rangle_u|0\rangle_v.
\end{equation}
A second qudit Toffoli,
controlled by the $u$ and $\xi$ registers,
then writes $u\xi=g\xi^2$ into $v$
\begin{equation}
|\xi\rangle|g\rangle|g\xi\rangle_u|0\rangle_v
\longmapsto
|\xi\rangle|g\rangle|g\xi\rangle_u|g\xi^2\rangle_v.
\end{equation}
Hence the three values held by the relevant registers are
\begin{equation}
(g,u,v)=(g,g\xi,g\xi^2).
\end{equation}
Multiplying the polynomials of Eq.~\eqref{eq:type-indicators} by $g$
and substituting $u=g\xi$ and $v=g\xi^2$ gives
\begin{align}
g f_0(\xi)
&=\tfrac12\bigl(g\xi^2-3g\xi+2g\bigr)
 =\tfrac12(v-3u+2g),\nonumber\\
g f_1(\xi)
&=2g\xi-g\xi^2
 =2u-v,\nonumber\\
g f_2(\xi)
&=\tfrac12\bigl(g\xi^2-g\xi\bigr)
 =\tfrac12(v-u).
\end{align}
Each $h_j$ is a linear function of the labels $(g,u,v)$
and can be computed reversibly on one of those registers.
For example, the linear transformation
\begin{equation}
|g\rangle|u\rangle|v\rangle
\longmapsto
\left|g-\frac32u+\frac12v\right\rangle|u\rangle|v\rangle
=
|h_0\rangle|u\rangle|v\rangle
\end{equation}
is invertible,
since $g=h_0+\frac32u-\frac12v$.
Such transformations are generalised Clifford operations,
so no additional non-Clifford gates are required to compute or uncompute the $h_j$ once $u$ and $v$ are available.

Since these arguments hold on every computational-basis state in the promised subspace,
they also hold for arbitrary superpositions by linearity.
\end{proof}

\begin{corollary}
\label{cor:type-zero-indicator}
For $\xi\in\{0,1,2\}\subset\mathbb F_d$, the polynomial
\begin{equation}
\label{eq:zt}
 z_\xi=(1-\xi)\Bigl(1-\frac \xi2\Bigr)
 =
 \begin{cases}
 1,&\xi=0,\\
 0,&\xi=1,2
 \end{cases}
\end{equation}
is an indicator for $\xi=0$.
Given a clean copy qudit and a clean target qudit,
$z_\xi$ can be written into the target using only one qudit Toffoli,
up to Cliffords.
\end{corollary}

\begin{proof}
By Lemma~\ref{lem:type-indicators},
\begin{equation}
z_\xi=f_0(\xi),
\end{equation}
so $z_\xi=1$ for $\xi=0$ and $z_\xi=0$ for $\xi=1,2$.

Let $a$ be a clean copy qudit and let $z$ be a clean target qudit.
A Clifford $\CSUM$ first copies the label $\xi$ into $a$,
after which the Clifford transformations $\xi\mapsto1-\xi$ on the first register and $a\mapsto1-a/2$ on the copy register give
\begin{equation}
|\xi\rangle|\xi\rangle_a|0\rangle_z
\longmapsto
|1-\xi\rangle
\left|1-\frac \xi2\right\rangle_a
|0\rangle_z.
\end{equation}
One qudit Toffoli can then write the product of these two labels into the target,
\begin{equation}
|1-\xi\rangle
\left|1-\frac \xi2\right\rangle_a
|0\rangle_z
\longmapsto
|1-\xi\rangle
\left|1-\frac \xi2\right\rangle_a
|z_\xi\rangle_z.
\end{equation}
The two transformations and the $\CSUM$ copy can then be reversed using Cliffords.
Thus the input label is restored,
the copy qudit returns to $|0\rangle$,
and the target contains the indicator.

Since the construction holds on every computational-basis state in the promised subspace,
it also holds for arbitrary superpositions by linearity.
\end{proof}

\section{Qudit block encoding}
\label{sec:qudit-be}

We now block encode $A=-H/\lambda$ on the qudit register in two stages.
We first construct a local plaquette block encoding,
and then promote this to the full lattice via a qudit adaptation of unary iteration over a binary-valued register of qudits.

\subsection{Local plaquette block encoding}
\label{sec:local}

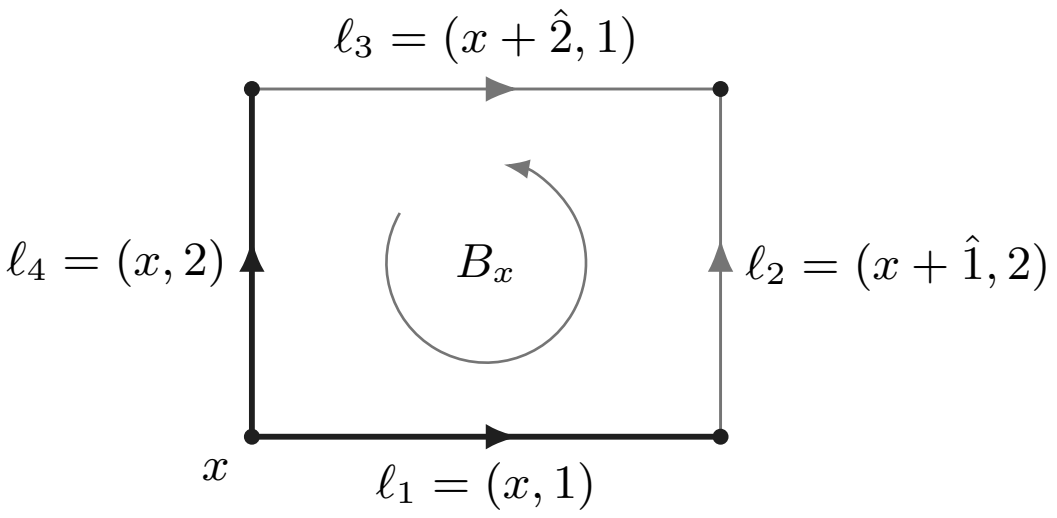
\begin{figure}[tbp]
\centering
\qdfigfont
\begin{tikzpicture}
  \coordinate (x)  at (0,0);    \coordinate (r)  at (3.1,0);
  \coordinate (u)  at (0,2.3);  \coordinate (ru) at (3.1,2.3);
  \coordinate (c)  at (1.55,1.15);
  \draw[qd link]      (x) -- (r);
  \draw[qd link]      (x) -- (u);
  \draw[qd link weak] (r) -- (ru);
  \draw[qd link weak] (u) -- (ru);
  \draw[qd loop] (c) ++(150:6.6mm)
        arc[start angle=150, delta angle=290, radius=6.6mm];
  \node at (c) {$B_x$};
  \foreach \s in {x,r,u,ru}{\node[qd site] at (\s) {};}
  \node[qd linklabel, below] at ($(x)!0.5!(r)$)  {$\ell_1=(x,1)$};
  \node[qd linklabel, left]  at ($(x)!0.5!(u)$)  {$\ell_4=(x,2)$};
  \node[qd linklabel, right] at ($(r)!0.5!(ru)$) {$\ell_2=(x+\hat1,2)$};
  \node[qd linklabel, above] at ($(u)!0.5!(ru)$) {$\ell_3=(x+\hat2,1)$};
  \node[qd sitelabel, below left] at (x) {$x$};
\end{tikzpicture}
\caption{\label{fig:plaquette-convention}
Plaquette and link-orientation convention for the origin $x$.
The solid links $\ell_1=(x,1)$ and $\ell_4=(x,2)$ are the outgoing links assigned to the local electric terms,
and the loop indicates the orientation of the magnetic word $B_x$.}
\end{figure}

We partition $H=\sum_x h_x$ into cells,
i.e. one per plaquette,
and fix the orientation convention of Fig.~\ref{fig:plaquette-convention},
such that for the plaquette with lower-left corner $x$ the four oriented links are $\ell_1=(x,1)$,
$\ell_2=(x+\hat1,2)$,
$\ell_3=(x+\hat2,1)$,
and $\ell_4=(x,2)$.
Then assigning the two outgoing links $\ell_1,\ell_4$ to $x$ gives the local Hamiltonian
\begin{equation}
\label{eq:hx}
 h_x=-\Gamma(X_{\ell_1}+X_{\ell_1}^{\dagger}+X_{\ell_4}+X_{\ell_4}^{\dagger})
     -K(B_x+B_x^{\dagger}),
\end{equation}
so that $H=\sum_xh_x$ with local one-norm $\lambda_{\square}=4\Gamma+2K$.

In Eq.~\eqref{eq:hx},
the six terms factorise as three differing types times two signs.
We can therefore introduce an index register with just two qudits,
where a ternary-valued qudit $\xi\in\{0,1,2\}$ labels the type,
\begin{equation}
\label{eq:type-words}
 V_{x,0}=X_{\ell_1},\qquad V_{x,1}=X_{\ell_4},\qquad V_{x,2}=B_x,
\end{equation}
and a binary-valued qudit chooses the exponent (e.g. $X$ or $X^\dagger$) through
\begin{equation}
\label{eq:sign-value}
 g=g(s)=1-2s\in\{+1,-1\}\subset\mathbb F_d.
\end{equation}
Therefore,  the selected local term is $V_{x,\xi}^{\,g}$,
and the six populated $(\xi,s)$ basis states label the six Hamiltonian terms.

\begin{proposition}
\label{prop:local-block}
Let the local PREPARE oracle $P_{\square}$ act on the two label qudits as
\begin{equation}
\label{eq:G-ts}
\begin{split}
 P_{\square}|0,0\rangle_{\xi,s}&=|G_{\xi s}\rangle\\
 &=a_E\!\!\sum_{\xi\in\{0,1\}}\sum_{s\in\{0,1\}}\!\!|\xi,s\rangle
 \;+\;a_B\!\!\sum_{s\in\{0,1\}}\!\!|2,s\rangle,
\end{split}
\end{equation}
and let the local SELECT oracle be
\begin{equation}
\label{eq:local-selector}
 S_{\xi s}=\sum_{\xi,s}|\xi,s\rangle\!\langle \xi,s|\otimes V_{x,\xi}^{\,g(s)} .
\end{equation}
Then the local block-encoding unitary
\begin{equation}
\label{eq:local-U}
 U_{\square}=(P_{\square}^{\dagger}\otimes I)\,S_{\xi s}\,
 (P_{\square}\otimes I)
\end{equation}
satisfies
\begin{equation}
 (\langle0|\otimes I)\,U_{\square}\,(|0\rangle\otimes I)
 =A_{\square}=-\frac{h_x}{\lambda_{\square}},
\label{eq:local-block}
\end{equation}
with $|0\rangle=|0,0\rangle_{\xi,s}$.
The oracle $P_{\square}$ costs three embedded $SU(2)$ rotations up to Clifford gates
and $S_{\xi s}$ costs two qudit Toffolis,
so one query to $U_{\square}$ costs two qudit Toffolis and six embedded $SU(2)$ rotations.
\end{proposition}

\begin{proof}
Choosing the angles $\theta$ by
\begin{align}
 \cos(\theta/2)&=2a_E=2\sqrt{\Gamma/\lambda_\square},\nonumber\\
 \sin(\theta/2)&=\sqrt2a_B=\sqrt{2K/\lambda_\square},
\end{align}
and starting from $|0,0\rangle_{\xi,s}$, the circuit
\begin{equation}
\label{eq:local-prep-circuit}
 P_{\square}=
 R^{(0,1)}_{Y,s}\!\left(\tfrac\pi2\right)\,
 R^{(0,1)}_{Y,\xi}\!\left(\tfrac\pi2\right)\,
 R^{(0,2)}_{Y,\xi}(\theta)
\end{equation}
produces $|G_{\xi s}\rangle$.
Thus $P_\square$ uses three embedded rotations.

We can write the signed exponent $g=1-2s$ of Eq.~\eqref{eq:sign-value} onto a work qudit by a Clifford transformation,
and form on two further work qudits
\begin{equation}
\label{eq:local-moments}
 u=g\xi,\qquad v=u\xi=g\xi^2,
\end{equation}
using one qudit Toffoli for each.
By Lemma~\ref{lem:type-indicators}, the exponents are
\begin{equation}
 h_j=g\,f_j(\xi)=g\,\delta_{\xi,j},
\end{equation}
and each is a linear function of $(g,u,v)$.
These values can thus be formed in place by an invertible Clifford change of variables,
i.e.
\begin{equation}
\label{eq:local-expose-shears}
\begin{aligned}
(g,u,v)&\longmapsto(h_0,u,v),\\
(g,u,v)&\longmapsto(g,h_1,v),\\
(g,u,v)&\longmapsto(g,u,h_2).
\end{aligned}
\end{equation}
The three $h_j$ are generated sequentially from $(g,u,v)$,
reusing the same work registers.
For each populated value $\xi\in\{0,1,2\}$, one of $h_0,h_1,h_2$ is nonzero,
where that value equals the signed exponent $g=\pm1$, while the other two vanish.
Table~\ref{tab:local-lcu-branches} collects the PREPARE amplitudes, the intermediate values, and the selected generalised-Pauli words for all six populated label states $(\xi,s)$.

For each $j$, the SELECT oracle then performs
\begin{equation}
\label{eq:expose-use-restore}
 \text{compute }h_j
 \;\longrightarrow\;
 \text{apply CX or CZ}
 \;\longrightarrow\;
 \text{uncompute }h_j .
\end{equation}
For $j=0,1$,
a $\CSUM$ from the qudit holding $h_j$ into the corresponding outgoing link $\ell_1$ or $\ell_4$ applies $X_{\ell}^{\,h_j}$.
For $j=2$, the four controlled phases
\begin{equation}
\label{eq:magnetic-readout}
 CZ_{h_2,\ell_1}\,CZ_{h_2,\ell_2}\,
 CZ^{-1}_{h_2,\ell_3}\,CZ^{-1}_{h_2,\ell_4}
\end{equation}
contribute $\omega^{h_2\Phi_x}$,
where $\Phi_x=q_{\ell_1}+q_{\ell_2}-q_{\ell_3}-q_{\ell_4}$,
and hence apply $B_x^{\,h_2}$.
Since $h_j=0$ for the two inactive types,
this gives the identity,
while for the selected type $h_j=g$ gives the term or its adjoint.

\begin{table*}[tbp]
\caption{\label{tab:local-lcu-branches}
Local SELECT branches for the six populated label states $(\xi,s)$.
The label $\xi=0,1,2$ selects $X_{\ell_1}$, $X_{\ell_4}$, or $B_x$,
while $s$ sets $g=1-2s$ and hence selects the word or its adjoint.
The PREPARE amplitudes are $a_E=\sqrt{\Gamma/\lambda_\square}$ and $a_B=\sqrt{K/\lambda_\square}$,
with $\lambda_\square=4\Gamma+2K$.
The intermediate products $u=g\xi$ and $v=g\xi^2$ give $h_j=g\delta_{\xi,j}$,
so  one $h_j$ supplies the exponent of the selected term.}
\centering
\footnotesize
\begin{ruledtabular}
\begin{tabular}{ccccccccc}
$(\xi,s)$ & amplitude & $g=1-2s$ & $u=g\xi$ & $v=g\xi^2$ & $h_0$ & $h_1$ & $h_2$ & selected term\\
\colrule
$(0,0)$ & $a_E$ & $+1$ & $0$  & $0$  & $+1$ & $0$  & $0$  & $X_{\ell_1}$\\
$(0,1)$ & $a_E$ & $-1$ & $0$  & $0$  & $-1$ & $0$  & $0$  & $X_{\ell_1}^{\dagger}$\\
$(1,0)$ & $a_E$ & $+1$ & $+1$ & $+1$ & $0$  & $+1$ & $0$  & $X_{\ell_4}$\\
$(1,1)$ & $a_E$ & $-1$ & $-1$ & $-1$ & $0$  & $-1$ & $0$  & $X_{\ell_4}^{\dagger}$\\
$(2,0)$ & $a_B$ & $+1$ & $+2$ & $+4$ & $0$  & $0$  & $+1$ & $B_x$\\
$(2,1)$ & $a_B$ & $-1$ & $-2$ & $-4$ & $0$  & $0$  & $-1$ & $B_x^{\dagger}$
\end{tabular}
\end{ruledtabular}
\end{table*}

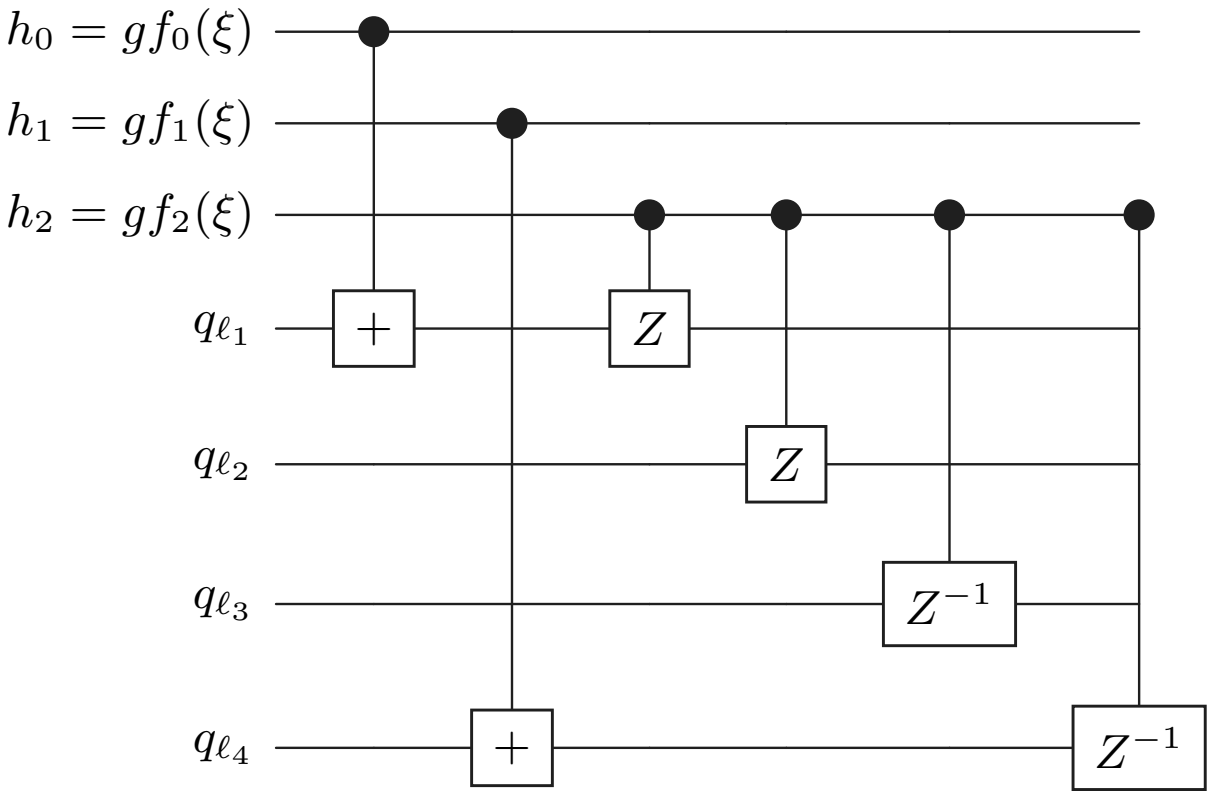
\begin{figure}[tbp]
\centering
\qdfigfont
\begin{quantikz}
  \lstick{$h_0=g f_0(\xi)$} & \ctrl{3} &          &          &          &               &               \\
  \lstick{$h_1=g f_1(\xi)$} &          & \ctrl{5} &          &          &               &               \\
  \lstick{$h_2=g f_2(\xi)$} &          &          & \ctrl{1} & \ctrl{2} & \ctrl{3}      & \ctrl{4}      \\
  \lstick{$q_{\ell_1}$}   & \qsum    &          & \gate{Z} &          &               &               \\
  \lstick{$q_{\ell_2}$}   &          &          &          & \gate{Z} &               &               \\
  \lstick{$q_{\ell_3}$}   &          &          &          &          & \gate{Z^{-1}} &               \\
  \lstick{$q_{\ell_4}$}   &          & \qsum    &          &          &               & \gate{Z^{-1}}
\end{quantikz}
\caption{\label{fig:local-selector-circuit}
Schematic local SELECT action for one plaquette.
The values $h_j=g f_j(\xi)=g\delta_{\xi,j}$ are used as the exponents in $X_{\ell_1}^{h_0}$, $X_{\ell_4}^{h_1}$, and $B_x^{h_2}=Z_{\ell_1}^{h_2}Z_{\ell_2}^{h_2}
Z_{\ell_3}^{-h_2}Z_{\ell_4}^{-h_2}$, respectively.
On the populated label subspace  one $h_j$ is nonzero,
so the circuit applies the selected generalised-Pauli word $V_{x,\xi}^{g(s)}$.
All gates shown are Clifford once the $h_j$ have been computed.}
\end{figure}

Thus the action on a basis state is
\begin{equation}
\label{eq:selector-basis-action}
\begin{split}
 |\xi,s\rangle|\psi\rangle
 &\longmapsto
 |\xi,s\rangle\,
 X_{\ell_1}^{\,g\delta_{\xi,0}}X_{\ell_4}^{\,g\delta_{\xi,1}}B_x^{\,g\delta_{\xi,2}}
 |\psi\rangle\\
 &=|\xi,s\rangle\,V_{x,\xi}^{\,g(s)}|\psi\rangle.
\end{split}
\end{equation}
For this local construction, the work qudits can be returned to $|0\rangle$,
$v$ then $u$ by the measurement-based uncomputation of Lemma~\ref{lem:temporary-product},
and $g$ by the inverse Clifford.
The SELECT oracle therefore costs two qudit Toffolis up to Cliffords.

\end{proof}

\subsection{Iteration over the lattice}
\label{sec:address}

To reach the full lattice,
we promote the local SELECT oracle to
\begin{equation}
\label{eq:address-select-target}
 S_{\rm full}
 =
 \sum_{x=0}^{N_\square-1}
 |x\rangle\!\langle x|
 \otimes S_{\square}^{(x)},
\end{equation}
with the plaquette index prepared uniformly.
We encode the index $x$ in $b=\log_2 N_\square$ binary-valued qudits
and realise Eq.~\eqref{eq:address-select-target} using a qudit adaptation of unary iteration~\cite{babbush2018encoding}.
Unary iteration makes the indicator associated with each plaquette index available in sequence,
requiring only $O(b)$ work qudits.

In the qubit construction,
these indicators are formed in sequence by temporary ANDs.
For binary-valued qudits,
multiplication likewise implements logical AND,
while the complementary value is obtained by the Clifford map $q\mapsto1-q$.
Lemma~\ref{lem:complementary-branch} therefore allows the products with $q$ and with $1-q$ to be formed in turn
using one qudit Toffoli and a Clifford update,
with the temporary product erased by the procedure of Lemma~\ref{lem:temporary-product}.
Thus the unary iteration can be carried out entirely with generalised Cliffords and qudit Toffolis.

The uniform register is a product state and the full preparation is
\begin{equation}
 \PREP_{\rm full}|0^{\,b}\rangle|00\rangle_{\xi,s}
 =\Big(2^{-b/2}\!\!\sum_{x=0}^{N_\square-1}\!|x\rangle\Big)
 \otimes|G_{\xi s}\rangle.
\label{eq:address-prep}
\end{equation}
This requires one embedded $R_Y^{(0,1)}(\pi/2)$ rotation per qudit
alongside the three rotations of Proposition~\ref{prop:local-block},
giving a total of $b+3$ embedded $SU(2)$ rotations.
Note that a lattice whose side is not a power of two would need a general uniform-state preparation~\cite{shukla2024uniform},
whose cost we do not include.

To implement $S_{\rm full}$, we use three complete unary-iteration passes,
one for each type $j\in\{0,1,2\}$,
where $j$ is the fixed type associated with the current pass.
A unary-iteration pass applies the complete unary-iteration sequence to all plaquette indices at fixed $j$.

The work qudits holding $u=g\xi$ and $v=g\xi^2$ are formed once before the first pass and retained across all three passes.
For a fixed $j$, the reversible Clifford change of variables in Eq.~\eqref{eq:local-expose-shears} produces the corresponding exponent
\begin{equation} 
\label{eq:fixed-type-exponent}
 r=h_j=g f_j(\xi). 
\end{equation} 
The complete fixed-$j$ unary-iteration pass is performed while this value is available.
The Clifford change of variables is then reversed, restoring $(g,u,v)$ for the next pass.

Let $\lvert q\rangle=\lvert q_{b-1}\cdots q_0\rangle$ denote the binary-valued plaquette-index register,
and let $\delta_x(q)$ be the indicator of the basis value $x$.
During the fixed-$j$ unary-iteration pass, the control available when the sweep reaches plaquette $x$ is therefore
\begin{equation} 
\label{eq:scaled-address-indicator} 
 r\delta_x(q) 
 = 
 \begin{cases} 
 r,&q=x,\\ 
 0,&q\neq x. 
 \end{cases} 
\end{equation} 
If $W_{x,j}^{a}$ denotes the type-$j$ generalised-Pauli word at plaquette $x$ raised to the field-valued exponent $a$,
this value directly controls the operation $W_{x,j}^{\,r\delta_x(q)}$.
A complete pass for fixed $j$ implements 
\begin{equation} 
\label{eq:desired-fixed-type-pass} 
 \lvert q\rangle\lvert r\rangle\lvert\psi\rangle 
 \longmapsto 
 \lvert q\rangle\lvert r\rangle 
 W_{q,j}^{r}\lvert\psi\rangle. 
\end{equation} 
 
For clarity, we show the circuit to implement this for $b=2$,
with plaquette-index register $\lvert q_1q_0\rangle$.
The four required values are 
\begin{align} 
r\delta_{11}(q)&=rq_1q_0,\nonumber\\ 
r\delta_{10}(q)&=rq_1(1-q_0),\nonumber\\ 
r\delta_{01}(q)&=r(1-q_1)q_0,\nonumber\\ 
r\delta_{00}(q)&=r(1-q_1)(1-q_0). 
\label{eq:four-address-indicators} 
\end{align} 
For any computational-basis value $q_1q_0$,
one of these is equal to $r$ and the other three vanish.
Starting from 
\begin{equation} 
\label{eq:unary-four-input} 
\lvert q_1q_0\rangle 
\lvert r\rangle 
\lvert0\rangle_p 
\lvert0\rangle_a 
\lvert\psi\rangle, 
\end{equation} 
with $p$, $a$ ancillas,
a first qudit Toffoli writes $rq_1$ into $p$,
\begin{equation} 
\label{eq:unary-top-product} 
\lvert q_1q_0\rangle 
\lvert r\rangle 
\lvert0\rangle_p 
\lvert0\rangle_a 
\lvert\psi\rangle 
\longmapsto 
\lvert q_1q_0\rangle 
\lvert r\rangle 
\lvert rq_1\rangle_p 
\lvert0\rangle_a 
\lvert\psi\rangle. 
\end{equation} 
Thus $p$ contains $r$ when $q_1=1$ and zero when $q_1=0$.
A second qudit Toffoli then writes $pq_0$ into $a$, 
\begin{equation} 
\label{eq:unary-leaf-eleven} 
\lvert q_1q_0\rangle\lvert rq_1\rangle_p 
\lvert0\rangle_a 
\longmapsto 
\lvert q_1q_0\rangle\lvert rq_1\rangle_p 
\lvert rq_1q_0\rangle_a. 
\end{equation} 
The ancilla now contains $r\delta_{11}(q)$ and therefore controls the Clifford operation 
\begin{equation} 
 W_{11,j}^{a}. 
\end{equation} 
 
After this operation,
apply the Clifford update $a\mapsto p-a$.
Since $a=pq_0$,
this gives
\begin{equation} 
p-a 
= 
p-pq_0 
= 
p(1-q_0) 
= 
rq_1(1-q_0) 
= 
r\delta_{10}(q). 
\end{equation} 
The same ancilla qudit can therefore now control $W_{10,j}^{a}$.
Once the $11$ and $10$ operations have been applied,
$a$ is erased by Fourier-basis measurement and the Clifford correction of Lemma~\ref{lem:temporary-product}.
 
\begin{figure*}[!t]
\centering
\qdfigfont
\begin{quantikz}[wire types={q,q,q,q,q,b}]
  \lstick{$r$}                           & \ctrl{2} &          &               &            &               &         &            &          &               &            &               &         &         \\
  \lstick{$q_1$}                         & \ctrl{1} &          &               &            &               &         &            &          &               &            &               &         &         \\
  \lstick{$\ket{0}_p$}                   & \qsum    & \ctrl{2} &               &            &               &         & \qaff{r-p} & \ctrl{2} &               &            &               &         & \qmeasF \\
  \lstick{$q_0$}                         &          & \ctrl{1} &               &            &               &         &            & \ctrl{1} &               &            &               &         &         \\
  \lstick{$\ket{0}_a$}                   &          & \qsum    & \ctrl{1}      & \qaff{p-a} & \ctrl{1}      & \qmeasF &            & \qsum    & \ctrl{1}      & \qaff{p-a} & \ctrl{1}      & \qmeasF &         \\
  \lstick{$\ket{\psi}_{\mathrm{links}}$} &          &          & \gate{W_{11}} &            & \gate{W_{10}} &         &            &          & \gate{W_{01}} &            & \gate{W_{00}} &         &
\end{quantikz}
\caption{\label{fig:unary-four}
Unary iteration for a four-plaquette ($b=2$) SELECT pass at fixed $j$.
The value $r$ is used to compute $p=rq_1$ and $a=pq_0$ in the work qudits,
making available in sequence $r\delta_{11}(q)$, $r\delta_{10}(q)$, $r\delta_{01}(q)$, and $r\delta_{00}(q)$.
The Clifford updates $a\mapsto p-a$ and $p\mapsto r-p$ generate the complementary branches.
Measurement-based uncomputation uses Fourier-basis measurement with Clifford feed-forward to erase the work qudits.}
\end{figure*}
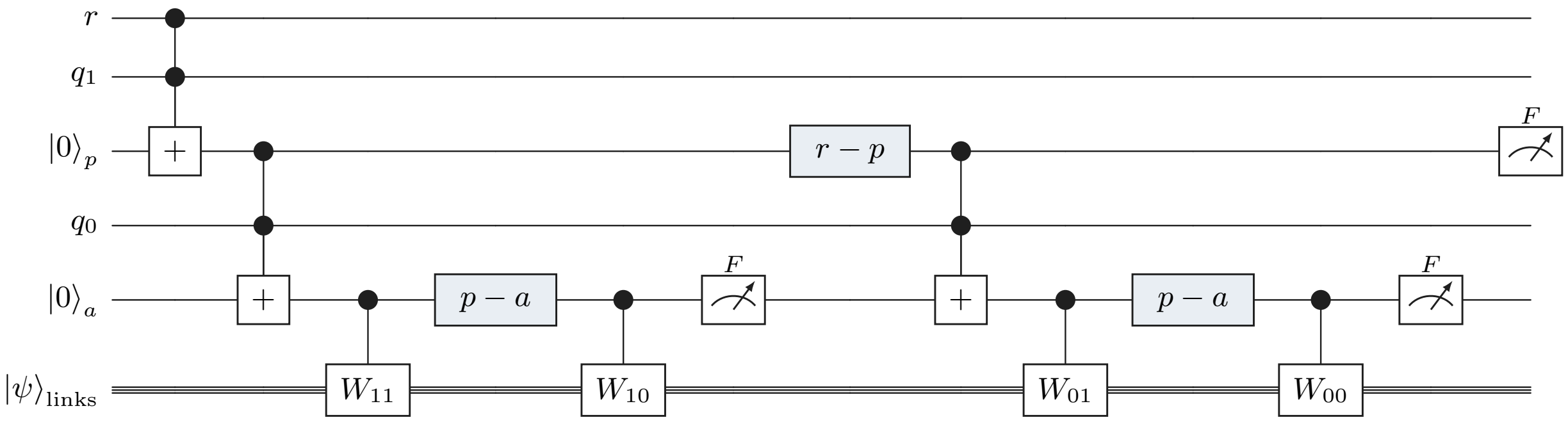

The Clifford update $p\mapsto r-p$ then changes the value in $p$ to $r(1-q_1)$.
Repeating the same two steps gives the $01$ and $00$ controls.
The complete $b=2$ circuit is shown in Fig.~\ref{fig:unary-four}. 
 
The same construction extends recursively to $b$ binary-valued plaquette-index qudits.
One qudit Toffoli forms each required product,
while Lemma~\ref{lem:complementary-branch} gives the corresponding complementary value by a Clifford update.
Each work qudit is erased by the procedure of Lemma~\ref{lem:temporary-product} once its value is no longer required.
Appendix~\ref{app:address-ledger} gives the construction for arbitrary $b$,
and shows the $N_\square-1$ qudit-Toffoli count for one unary-iteration pass at fixed $j$.
 
\begin{proposition} 
\label{prop:address} 
Let $\PREP_{\rm full}$ be the qudit PREPARE oracle of Eq.~\eqref{eq:address-prep},
acting on the $b$ binary-valued plaquette-index qudits and the two label qudits,
and let $S_{\rm full}$ be the qudit SELECT oracle of Eq.~\eqref{eq:address-select-target}.
Then the qudit block-encoding unitary 
\begin{equation} 
\label{eq:address-U} 
 U_{\rm BE}^{\rm qd} 
 = 
 (\PREP_{\rm full}^{\dagger}\otimes I)\,S_{\rm full}\, 
 (\PREP_{\rm full}\otimes I) 
\end{equation} 
satisfies  
\begin{equation} 
\label{eq:address-projected} 
 (\langle0|\otimes I)\,U_{\rm BE}^{\rm qd}\,(|0\rangle\otimes I) 
 = 
 A 
 = 
 -\frac{H}{\lambda}, 
\end{equation} 
with $|0\rangle=|0^{\,b}\rangle_{\rm plaq}|0,0\rangle_{\xi,s}$ and $\lambda$ as in Eq.~\eqref{eq:A-lambda}.
The cost of one query to $U_{\rm BE}^{\rm qd}$ is 
\begin{align} 
\label{eq:address-be} 
 C_{\rm BE}^{\rm qd}&=3N_{\square}-1,& 
 R_{\rm BE}^{\rm qd}&=2b+6,\nonumber\\ 
 n_{\rm BE}^{\rm qd}&=2N_{\square}+2b+5, 
\end{align} 
counting qudit Toffolis, embedded rotations, and logical qudits, respectively. 
\end{proposition} 
 
\begin{proof} 
Since $S_{\rm full}$ is block diagonal in the plaquette index, 
\begin{equation} 
\label{eq:address-projection} 
\begin{split} 
 &(\langle0|\otimes I)\,U_{\rm BE}^{\rm qd}\,(|0\rangle\otimes I)\\ 
 &\quad= 
 \frac1{N_\square}\sum_x 
 (\langle G_{\xi s}|\otimes I)\, 
 S_{\square}^{(x)}\, 
 (|G_{\xi s}\rangle\otimes I)\\ 
 &\quad= 
 \frac1{N_\square}\sum_x 
 \left(-\frac{h_x}{\lambda_\square}\right) 
 = 
 -\frac{H}{\lambda} 
 = 
 A, 
\end{split} 
\end{equation} 
using Eq.~\eqref{eq:local-block} at each plaquette and $\lambda=N_\square\lambda_\square$ from Eq.~\eqref{eq:A-lambda}.

For the Toffoli count,
the two products $u=g\xi$ and $v=u\xi=g\xi^2$ of Sec.~\ref{sec:local} are formed once and reused across all three passes,
at a cost of two qudit Toffolis.
For $N_\square=2^b$ plaquettes, each unary-iteration pass at fixed $j$ requires $N_\square-1$ qudit Toffolis,
as shown in Appendix~\ref{app:address-ledger}.
Hence 
\begin{equation} 
C_{\rm BE}^{\rm qd} 
= 
2+3(N_\square-1) 
= 
3N_\square-1. 
\end{equation} 
 
The PREPARE oracle uses one embedded rotation for each of the $b$ plaquette-index qudits
and three embedded rotations to prepare $|G_{\xi s}\rangle$.
Thus $\PREP_{\rm full}$ uses $b+3$ rotations,
and the full query $U_{\rm BE}^{\rm qd}$ of Eq.~\eqref{eq:address-U},
which contains $\PREP_{\rm full}$ and its inverse,
uses
\begin{equation} 
R_{\rm BE}^{\rm qd} 
= 
2(b+3) 
= 
2b+6. 
\end{equation} 
 
Finally, the total number of logical qudits is $2N_\square$ link qudits,
$b$ plaquette-index qudits,
at most $b$ work qudits used by the unary-iteration circuit,
the two labels $\xi$ and $s$,
the sign qudit $g$,
and the two product qudits $u$ and $v$.
Therefore 
\begin{equation} 
n_{\rm BE}^{\rm qd} 
= 
2N_\square+b+b+2+1+2 
= 
2N_\square+2b+5. 
\end{equation} 
\end{proof}

\section{Qubit construction}
\label{sec:qubit-baseline}

The qubit construction stores each link value $q\in\{0,\ldots,d-1\}$ in $m_q=\lceil\log_2 d\rceil$ qubits.
The remaining computational-basis states $d,\ldots,2^{m_q}-1$ are unused.
In this section, 
we construct a qubit block encoding of the same operator $A=-H/\lambda$.
We note that the construction given in this section is intended as a matched qubit construction,
rather than an optimisation over all possible qubit circuits.
Alternative qubit approaches for real time evolution include other block-encoding and qubitization approaches~\cite{PRXQuantum.5.040347,Anderson2025solvinglatticegauge},
and product-formula ~\cite{Childs2021Trotter,Kan_2023}.
These may yield different resource costs,
and exploring them is beyond the scope of this work.

\subsection{PREPARE and SELECT Oracles}
\label{sec:qb-labels}

We introduce a qubit index register,
which carries the $b$-bit plaquette index together with three label bits.
These three bits are a `term' bit $\sigma$,
which chooses an electric ($\sigma=0$) or a magnetic ($\sigma=1$) term,
a direction bit $\mu$,
which chooses one of the two outgoing links assigned to the plaquette and is idle in the magnetic sector,
and a sign bit $s$,
which chooses a term ($s=0$) or its adjoint ($s=1$).
The qubit PREPARE oracle $\PREP_{\rm qb}$ thus prepares the index state $\PREP_{\rm qb}|0\rangle=|\chi_{\rm qb}\rangle$,
where
\begin{align}
\label{eq:qb-index-state}
 |\chi_{\rm qb}\rangle&=\frac1{\sqrt{N_{\square}}}\sum_x|x\rangle\,
 |G_{\rm qb}\rangle_\sigma\,|+\rangle_\mu|+\rangle_s,\nonumber\\
 |G_{\rm qb}\rangle_\sigma&=
 \sqrt{\tfrac{2\Gamma}{2\Gamma+K}}\,|0\rangle_\sigma
 +\sqrt{\tfrac{K}{2\Gamma+K}}\,|1\rangle_\sigma.
\end{align}
In the magnetic sector the two $\mu$ states each carry half the weight and select the same word,
so the amplitudes reproduce the LCU weights of Table~\ref{tab:local-lcu-branches},
with the individual amplitudes listed in Table~\ref{tab:qubit-branches}.
Only the $\sigma$ amplitude needs an arbitrary rotation to prepare,
whereas the plaquette index ($N_\square=2^{2m}$) and the $\mu,s$ labels can be prepared using Hadamards.
The PREPARE oracle therefore requires just $R_{\rm BE}^{\rm qb}=1$ rotation. 

The qubit SELECT oracle applies the term indexed by $(x,\sigma,\mu,s)$.
Writing
\begin{equation}
\label{eq:qb-words}
 W_{x,\sigma,\mu}=
 \begin{cases}
  X_{\ell_1(x)}, & \sigma=0,\ \mu=0,\\
  X_{\ell_4(x)}, & \sigma=0,\ \mu=1,\\
  B_x, & \sigma=1,
 \end{cases}
\end{equation}
the SELECT oracle is therefore
\begin{equation}
\label{eq:qb-select}
 S_{\rm qb}=\sum_{x,\sigma,\mu,s}|x,\sigma,\mu,s\rangle\!\langle x,\sigma,\mu,s|
 \otimes W_{x,\sigma,\mu}^{\,g(s)},
\end{equation}
where $g(s)=1-2s$.
The remainder of this section builds circuits to implement $S_{\rm qb}$.

\subsubsection{Unary Iteration}
Following Ref.~\cite{babbush2018encoding},
we use unary iteration over the $b$-qubit plaquette-index register to make the indicator for each index value available in sequence.
When the indicator associated with plaquette $x$ is available,
we denote it by $f_x$,
such that on a computational-basis plaquette-index state $\ket{y}$,
it has value $f_x=\delta_{x,y}$.
The complete unary iteration over the $N_\square$ plaquette indices requires $N_\square-1$ Toffolis.

While $f_x$ is available,
we combine it with the label bits $(\sigma,\mu,s)$ to form the controls required by the electric and magnetic parts of SELECT.
We write $c_B$ and $c_E$ for the magnetic and electric controls, respectively,
$c_{E,\mu}$ for the $\mu=1$ electric control,
and $c_{B,s}$ for the control that selects the adjoint magnetic term.
Writing $\wedge$ and $\oplus$ for logical AND and XOR,
and $\bar u=1\oplus u$ for the complement of a bit $u$,
these are
\begin{equation}
\label{eq:compressed-controls}
\begin{alignedat}{2}
c_B&=f_x\wedge\sigma,\qquad&
c_E&=f_x\oplus c_B=f_x\wedge\bar\sigma,
\\
c_{E,\mu}&=c_E\wedge\mu,&
c_{B,s}&=c_B\wedge s .
\end{alignedat}
\end{equation}
Only three temporary logical ANDs are required to compute these,
as $c_E$ doesn't need to be computed as a second conjunction with $f_x$.
This is because once $c_B=f_x\wedge\sigma$ has been formed,
a CNOT from $c_B$ to the unary-indicator ancilla maps
\begin{equation}
f_x\longmapsto f_x\oplus c_B=c_E .
\end{equation}
With $\sigma$, $\mu$, and $s$ index-register label bits, and $f_x$ as the unary-iteration work bit,
we thus require separate temporary work bits to store $c_B$, $c_{E,\mu}$, and $c_{B,s}$.
Moreover, $c_B\wedge c_E=0$,
so the electric and magnetic operations have disjoint support and may reuse the same arithmetic ancillae.

After the electric and magnetic operations controlled by these bits have been applied,
$c_{E,\mu}$ and $c_{B,s}$ are erased by measurement-based uncomputation while their factors remain available.
The XOR update is then reversed to restore $f_x$,
after which $c_B$ is erased while $f_x$ and $\sigma$ remain available,
before the unary-iteration work bit is uncomputed.

The three logical ANDs $c_B$, $c_{E,\mu}$ and $c_{B,s}$ therefore contribute three Toffolis for each plaquette index,
giving
\begin{equation}
\label{eq:qb-control-cost}
C_{\rm ctrl}^{\rm qb}=3N_\square .
\end{equation}
The same temporary ancillae are reused at the next step of the unary iteration.
Table~\ref{tab:qubit-branches} lists the eight populated label triples for $f_x=1$.

\begin{table}[tbp]
\caption{\label{tab:qubit-branches}Qubit PREPARE and SELECT branches for the eight populated label states $(\sigma,\mu,s)$ on the active unary-iteration branch $f_x=1$.
The labels $\sigma$, $\mu$, and $s$ select the electric or magnetic sector, electric direction, and word or its adjoint, respectively.
The PREPARE state and control variables are defined in Eqs.~\eqref{eq:qb-index-state} and~\eqref{eq:compressed-controls}.
The final column gives the signed electric register $a\equiv c_Eg(s)\pmod d$.}
\centering
\footnotesize
\begin{ruledtabular}
\begin{tabular}{cccccccc}
$(\sigma,\mu,s)$ & ampl. & selected word & $c_B$ & $c_E$ & $c_{E,\mu}$ & $c_{B,s}$ & $a$\\
\colrule
$(0,0,0)$ & $a_E$          & $X_{\ell_1(x)}$           & $0$ & $1$ & $0$ & $0$ & $1$\\
$(0,0,1)$ & $a_E$          & $X_{\ell_1(x)}^{\dagger}$ & $0$ & $1$ & $0$ & $0$ & $d-1$\\
$(0,1,0)$ & $a_E$          & $X_{\ell_4(x)}$           & $0$ & $1$ & $1$ & $0$ & $1$\\
$(0,1,1)$ & $a_E$          & $X_{\ell_4(x)}^{\dagger}$ & $0$ & $1$ & $1$ & $0$ & $d-1$\\
$(1,0,0)$ & $a_B/\sqrt2$   & $B_x$                     & $1$ & $0$ & $0$ & $0$ & $0$\\
$(1,0,1)$ & $a_B/\sqrt2$   & $B_x^{\dagger}$           & $1$ & $0$ & $0$ & $1$ & $0$\\
$(1,1,0)$ & $a_B/\sqrt2$   & $B_x$                     & $1$ & $0$ & $0$ & $0$ & $0$\\
$(1,1,1)$ & $a_B/\sqrt2$   & $B_x^{\dagger}$           & $1$ & $0$ & $0$ & $1$ & $0$
\end{tabular}
\end{ruledtabular}
\end{table}

\subsubsection{Electric term}
\label{sec:qb-electric}

In the electric sector ($\sigma=0$) the selected word is either $X_{\ell_1(x)}^{g(s)}$ or $X_{\ell_4(x)}^{g(s)}$.
With $q_\ell\in\{0,\ldots,d-1\}$ the value stored on link $\ell$,
the circuit must implement
\begin{equation}
\label{eq:signed-modular-shift}
|q_{\ell_1}\rangle|q_{\ell_4}\rangle
\longmapsto
\bigl|q_{\ell_1}+c_E\bar{\mu}g(s)\bigr\rangle
\bigl|q_{\ell_4}+c_E\mu g(s)\bigr\rangle ,
\end{equation}
where both sums are modulo $d$.
Since $c_E=f_x\wedge\bar{\sigma}$,
the map is nontrivial only on the $|x\rangle$ component of the plaquette-index register in the electric sector.

We implement Eq.~\eqref{eq:signed-modular-shift} using a single call to a modular adder.
The control $c_E$ and sign $s$ are first encoded in a clean $m_q$-qubit register,
\begin{equation}
\label{eq:addend-load}
a(c_E,s)=
\begin{cases}
0,   & c_E=0,\\
1,   & c_E=1,\ s=0,\\
d-1, & c_E=1,\ s=1.
\end{cases}
\end{equation}
Since $d-1\equiv -1\pmod d$,
this is equivalently
\begin{equation}
\label{eq:addend-identity}
a(c_E,s)\equiv c_Eg(s)\pmod d .
\end{equation}

The state $|a(c_E,s)\rangle_a$ can be prepared with one temporary logical AND.
Starting from $|0\rangle_a$,
a CNOT from $c_E$ to the least-significant bit loads the integer $c_E$.
We then compute $w=c_E\wedge s$ into a clean ancilla,
so that $w=1$ only on the branch where the loaded value $1$ must become $d-1$.
For each bit position at which the $m_q$-bit representations of $1$ and $d-1$ differ,
a CNOT controlled by $w$ is applied to the corresponding qubit of register $a$.
The target positions are fixed by $d$,
so these operations are Clifford.
Therefore
\begin{equation}
\label{eq:addend-basis}
\begin{split}
|c_E,s\rangle|0\rangle_w|0\rangle_a
&\longmapsto
|c_E,s\rangle|w\rangle_w|c_E\rangle_a\\
&\longmapsto
|c_E,s\rangle|w\rangle_w|a(c_E,s)\rangle_a .
\end{split}
\end{equation}
Apart from the temporary AND used to form $w$,
all gates in Eq.~\eqref{eq:addend-basis} are Clifford.

It remains to select which of the two outgoing link registers is shifted by $a(c_E,s)$.
We apply the modular adder to the register in the $\ell_1(x)$ position.
When $c_{E,\mu}=1$,
an $m_q$-wide controlled-SWAP exchanges the registers of $\ell_1(x)$ and $\ell_4(x)$ before the addition,
and the same controlled-SWAP sequence is applied afterwards to restore them.
Since $c_{E,\mu}=c_E\wedge\mu$,
the modular adder acts on the $\ell_1(x)$ register for $\mu=0$ and $\ell_4(x)$ for $\mu=1$.
Using one Toffoli per controlled-SWAP up to Clifford gates,
the two controlled-SWAP sequences together cost $2m_q$ Toffolis.

The modular adder acts as
\begin{equation}
\label{eq:madd-contract}
\operatorname{MADD}_d:
|a\rangle|q\rangle
\longmapsto
|a\rangle|q+a\bmod d\rangle .
\end{equation}
After undoing the controlled swaps,
the register of Eq.~\eqref{eq:addend-load} is returned to $|0\rangle_a$
while retaining the temporary value $w$.
The same $w$-controlled CNOTs are applied again,
followed by the inverse of the CNOT that loaded $c_E$ into the least-significant bit.
The temporary logical AND $w=c_E\wedge s$ is then erased by measurement-based uncomputation.
Thus preparation and removal of the signed register together require one temporary logical AND,
costing one Toffoli.

For $\operatorname{MADD}_d$ we use the modular-adder construction of Ref.~\cite{luongo2024mbu}
with Toffoli cost $\tfrac{7}{2}m_q$ (in expectation,
however we treat this expected cost as fixed in our resource estimates)
and $4m_q+2$-qubits.
Combining this with the above preparation and the two controlled-SWAP banks gives
\begin{equation}
\label{eq:electric-branch-cost}
\begin{aligned}
C_{\rm elec}^{\rm qb}=
\frac{11}{2}m_q+1 .
\end{aligned}
\end{equation}
Over the complete unary iteration,
the electric construction therefore contributes $\left(\frac{11}{2}m_q+1\right)N_\square$ Toffolis.

\subsubsection{Magnetic term}
\label{sec:qb-magnetic}

The magnetic word is diagonal in the link basis.
With $\Phi_x=q_{\ell_1}+q_{\ell_2}-q_{\ell_3}-q_{\ell_4}$ the oriented flux of Fig.~\ref{fig:plaquette-convention}
\begin{equation}
\label{eq:B-diagonal}
 B_x^{\pm1}\,|q_{\ell_1}q_{\ell_2}q_{\ell_3}q_{\ell_4}\rangle
 =\omega^{\pm\Phi_x}\,|q_{\ell_1}q_{\ell_2}q_{\ell_3}q_{\ell_4}\rangle.
\end{equation}
This can be implemented by modular addition for controlled rotations ~\cite{sanders2020compilation},
i.e.
\begin{equation}
\begin{aligned}
 |\mathrm{PG}_d\rangle
 &=d^{-1/2}\sum_{y=0}^{d-1}\omega^{-y}|y\rangle,\\
 \mathrm{ADD}_a|\mathrm{PG}_d\rangle
 &=\omega^{a}|\mathrm{PG}_d\rangle.
\end{aligned}
\label{eq:gradient}
\end{equation}
Thus adding a link register into $|\mathrm{PG}_d\rangle$ gives that value as a phase
and returns the catalyst unchanged.

A $c_B$-controlled modular addition of the register holding $q_\ell$ into the catalyst acts on computational-basis states as
\begin{equation}
\label{eq:kickback-single}
\begin{aligned}
 &|c_B\rangle|q_\ell\rangle|\mathrm{PG}_d\rangle\\
 &\quad\longmapsto
 \omega^{c_B q_\ell}\,|c_B\rangle|q_\ell\rangle|\mathrm{PG}_d\rangle\\
 &\quad=|c_B\rangle\bigl(Z_\ell^{\,c_B}|q_\ell\rangle\bigr)|\mathrm{PG}_d\rangle ,
\end{aligned}
\end{equation}
and the corresponding subtraction realises $Z_\ell^{-c_B}$.
Note that here $Z_\ell$ denotes the $d$-dimensional Weyl
phase operator of Eq.~\eqref{eq:weyl},
rather than a single-qubit Pauli $Z$.
Four such operations (additions of $q_{\ell_1}$ and $q_{\ell_2}$,
subtractions of $q_{\ell_3}$ and $q_{\ell_4}$) therefore give
\begin{equation}
\label{eq:kickback-plaquette}
\begin{aligned}
 &|c_B\rangle|q\rangle|\mathrm{PG}_d\rangle\\
 &\quad\longmapsto
 \omega^{c_B\Phi_x}|c_B\rangle|q\rangle|\mathrm{PG}_d\rangle\\
 &\quad=|c_B\rangle\bigl(B_x^{\,c_B}|q\rangle\bigr)|\mathrm{PG}_d\rangle .
\end{aligned}
\end{equation}

The adjoint term is obtained by exchanging which link values enter with which sign.
A $c_{B,s}$-controlled swap of the pairs $(\ell_1,\ell_3)$ and $(\ell_2,\ell_4)$ sends
\begin{equation}
\label{eq:flux-sign-swap}
 \Phi_x=q_{\ell_1}+q_{\ell_2}-q_{\ell_3}-q_{\ell_4}
 \longmapsto
 q_{\ell_3}+q_{\ell_4}-q_{\ell_1}-q_{\ell_2}=-\Phi_x ,
\end{equation}
so the same four additions of Eq.~\eqref{eq:kickback-plaquette} give the phase $\omega^{-\Phi_x}$,
and the links are restored by the inverse controlled swap.
Combining with Eq.~\eqref{eq:kickback-plaquette},
we can thus apply $B_x^{\,c_Bg(s)}$ to the system register.

The costs are four $c_B$-controlled modular add/subtracts requiring $5m_q$ Toffolis each~\cite{litinski2023ecc},
together with a $c_{B,s}$-controlled exchange of the link-register pairs $(\ell_1,\ell_3)$ and $(\ell_2,\ell_4)$.
Each exchange requires $2m_q$ controlled-SWAPs, or equivalently $2m_q$ Toffolis up to Clifford gates,
so the magnetic term costs $24m_qN_\square$ over the lattice.
The phase-gradient state of Eq.~\eqref{eq:gradient} is an eigenstate of modular addition,
so phase kickback leaves the catalyst unchanged
and it need only be prepared once.
Thus, the restored catalyst is reused throughout the full evolution,
and this one-time catalyst preparation is treated as negligible relative to the full evolution cost
and is therefore excluded from the gate totals.

\subsection{Block-encoding cost}
\label{sec:qb-closure}

\begin{proposition}
\label{prop:qubit-baseline}
Let $\PREP_{\rm qb}$ be the qubit PREPARE oracle with $\PREP_{\rm qb}|0\rangle=|\chi_{\rm qb}\rangle$ of Eq.~\eqref{eq:qb-index-state},
and let $S_{\rm qb}$ be the qubit SELECT oracle of Eq.~\eqref{eq:qb-select}.
Then the qubit block-encoding unitary
\begin{equation}
\label{eq:qubit-U}
 U_{\rm BE}^{\rm qb}
 =(\PREP_{\rm qb}^{\dagger}\otimes I)\,S_{\rm qb}\,
 (\PREP_{\rm qb}\otimes I)
\end{equation}
satisfies 
\begin{equation}
\label{eq:qubit-projected}
 (\langle0|\otimes I)\,U_{\rm BE}^{\rm qb}\,(|0\rangle\otimes I)
 =A=-\frac{H}{\lambda}.
\end{equation}
The cost of implementing $ U_{\rm BE}^{\rm qb}$ is
\begin{align}
\label{eq:qubit-be}
 C_{\rm BE}^{\rm qb}
   &=\Bigl(\tfrac{59}{2}m_q+5\Bigr)N_{\square}-1,&
 R_{\rm BE}^{\rm qb}&=2,\nonumber\\
 n_{\rm BE}^{\rm qb}&=2N_{\square}m_q+2b+4m_q+7.
\end{align}
\end{proposition}

\begin{proof}
We start from an index-register basis state \(|y,\sigma,\mu,s\rangle\) and an arbitrary link state \(|\psi\rangle\).
During unary iteration,
every step \(x\neq y\) has \(f_x=0\),
so  both the electric and magnetic circuits act trivially.
At the step \(x=y\), the constructions above give
\begin{equation}
\begin{aligned}
&|y,\sigma,\mu,s\rangle|\psi\rangle
\\
&\quad\longmapsto
|y,\sigma,\mu,s\rangle
X_{\ell_1(y)}^{\bar{\sigma}\bar{\mu}g(s)}
\\
&\qquad{}\times
X_{\ell_4(y)}^{\bar{\sigma}\mu g(s)}
B_y^{\sigma g(s)}|\psi\rangle
\\
&\quad=
|y,\sigma,\mu,s\rangle
W_{y,\sigma,\mu}^{g(s)}|\psi\rangle .
\end{aligned}
\label{eq:qb-select-closure}
\end{equation}
Hence, by linearity,
the complete circuit implements \(S_{\rm qb}\) of Eq.~\eqref{eq:qb-select} on the encoded subspace.

Summing the $N_\square-1$ Toffolis of the unary iteration,
the $3N_\square$ Toffolis of the three temporary logical ANDs from Eq.~\eqref{eq:qb-control-cost},
the $(\tfrac{11}2m_q+1)N_\square$ Toffolis of the electric term from Eq.~\eqref{eq:electric-branch-cost},
and the $24m_qN_\square$ Toffolis of the magnetic term from Sec.~\ref{sec:qb-magnetic} gives
\begin{equation}
\begin{split}
 (N_\square-1)+3N_\square+\Bigl(\tfrac{11}{2}m_q+1\Bigr)N_\square
 +24m_qN_\square\\
 =\Bigl(\tfrac{59}{2}m_q+5\Bigr)N_\square-1
\end{split}
\end{equation}
Toffolis.
We require $2N_\square m_q$ link qubits,
$b$ plaquette-index qubits and $b-1$ unary-iteration work qubits,
three label qubits and three work qubits holding the temporary controls,
$3m_q+2$ additional qubits for the shared modular-arithmetic block,
and an $m_q$-qubit phase-gradient catalyst,
for a total of $2N_\square m_q+2b+4m_q+7$ logical qubits.
\end{proof}

Table~\ref{tab:block-query-summary} places the cost of the two block encodings side by side.
The qudit construction's non-Clifford count is $O(1)$ Toffolis per plaquette,
whereas the qubit construction requires $\Theta(\log d)$ per plaquette.
In the regime $N_\square\gg b$ the ratio of non-Clifford counts approaches $(\tfrac{59}2m_q+5)/3$.
The qudit construction carries more arbitrary rotations ($2b+6$ versus $2$),
though only a subleading $\Theta(\log N_\square)$.

\begin{table*}[tp]
\caption{\label{tab:walk-overheads}
Logical resource counts for the qudit and matched qubit block encodings and for one QSP layer.
The block-encoding rows give the cost of one query to $U_{\rm BE}$,
while the rows for a QSP layer give the cost of one $V_\phi$ or $V_\phi^\dagger$.
Here $N_\square=2^b$ is the number of plaquettes
and $m_q=\lceil\log_2 d\rceil$ is the number of qubits used to encode one $d$-level link.
Toffoli counts refer to qudit Toffolis for the qudit construction and Toffolis for the qubit construction,
while rotation counts refer to arbitrary embedded single-qudit $SU(2)$ rotations and arbitrary single-qubit rotations, respectively.
Logical-register counts give the numbers of logical qudits or qubits.
}\label{tab:block-query-summary}
\centering
\begin{ruledtabular}
\begin{tabular}{llccc}
construction & stage & Toffolis & rotations & logical qudits/qubits\\
\colrule
qudit & block encoding & $3N_\square-1$ & $2b+6$ & $2N_\square{+}2b{+}5$\\
 & total per QSP layer & $3N_\square+b+3$ & $2b+9$ & $2N_\square{+}2b{+}7$\\
qubit & block encoding & $\bigl(\tfrac{59}{2}m_q{+}5\bigr)N_\square-1$ & $2$ & $2N_\square m_q{+}2b{+}4m_q{+}7$\\
 & total per QSP layer & $\bigl(\tfrac{59}{2}m_q{+}5\bigr)N_\square+b+2$ & $4$ & $2N_\square m_q{+}2b{+}4m_q{+}9$
\end{tabular}
\end{ruledtabular}
\end{table*}

\section{Quantum Signal Processing}
\label{sec:time-evolution}

As discussed in Sec.~\ref{sec:qsp-convention},
in the convention of Eq.~\eqref{eq:conjugated-layer},
a QSP layer means one phased controlled-walk operation $V_\phi$ or $V_\phi^\dagger$,
consisting of one controlled query to $W$ or $W^\dagger$ together with its two phase rotations.
For either construction $\eta\in\{\mathrm{qd},\mathrm{qb}\}$, the walk defined in Sec.~\ref{sec:qsp-convention} specialises to
$W_\eta=\mathcal R_\eta U_\eta$~\cite{low2019qubitization},
where $U_\eta$ is the block-encoding unitary, including the PREPARE and its inverse, with a Hermitian SELECT oracle
and $\mathcal R_\eta$ is the reflection about the index-register zero state,
i.e.
\begin{equation}
\mathcal R_\eta=2\Pi^\eta_0-I,
\qquad
\Pi^\eta_0=|0^\eta_{\mathrm{idx}}\rangle\langle 0^\eta_{\mathrm{idx}}|\otimes I.
\end{equation}
Thus it remains to construct the controlled query $\mathcal C_{c_{\mathrm{QSP}}}(U_\eta)$
and the controlled reflection $\mathcal C_{c_{\mathrm{QSP}}}(\mathcal R_\eta)$.
We do this in the following section.

\subsection{The Hermitian query and its controlled implementation}
\label{sec:hermitian-query}

The two constructed block encodings project to the same operator $A$,
but the selected terms are generally not involutions.
A selected electric term contains $X_d^{\pm1}$
and a magnetic term contains $B_x^{\pm1}$,
which are not involutions for $d>2$.
Qubitization can be formulated for more general projected unitary oracles~\cite{low2019qubitization},
but for this reflection-product walk it is convenient to replace each SELECT by a Hermitian involution
before conjugating by PREPARE.

We can do this by noting that in both constructions the binary sign label $s$ already selects paired words $V$ and $V^\dagger$,
so flipping $s$ exchanges the two words.
This plays the role of the standard Hermitian extension of a non-Hermitian oracle,
but without introducing an additional direction register~\cite{low2019qubitization,berry2018eigenstates}.

Further, writing $U_\eta=(\PREP_\eta^{\dagger}\otimes I)J_\eta(\PREP_\eta\otimes I)$
shows that the two PREPARE oracles need no control of their own,
\begin{equation}
\label{eq:controlled-query-factorisation}
\mathcal C_{c_{\mathrm{QSP}}}(U_\eta) =
(\PREP_\eta^{\dagger}\otimes I)
\mathcal C_{c_{\mathrm{QSP}}}(J_\eta)
(\PREP_\eta\otimes I),
\end{equation}
because for $c_{\mathrm{QSP}}=0$ the operator $\mathcal C_{c_{\mathrm{QSP}}}(J_\eta)$ is the identity
and $\PREP_\eta^{\dagger}\PREP_\eta=I$ cancels.
Thus we only require that the SELECT oracle is a Hermitian involution.

\paragraph{Qudit Construction.}
Each term and its adjoint occur in Table~\ref{tab:local-lcu-branches} with equal amplitude,
and $|G_{\xi s}\rangle$ is invariant under the Clifford
\begin{equation}
\label{eq:Fs}
 F_s|s\rangle=|1-s\rangle.
\end{equation}
We define
\begin{align}
\label{eq:qd-J}
 J_{\rm qd}&=F_sS_{\rm full},\nonumber\\
 U_{\rm qd}&=(\PREP_{\rm full}^{\dagger}\otimes I)J_{\rm qd}
 (\PREP_{\rm full}\otimes I).
\end{align}
On the populated states,
\begin{equation}
\label{eq:qd-J-action}
 J_{\rm qd}|x,\xi,s\rangle|\psi\rangle
 =|x,\xi,1-s\rangle V_{x,\xi}^{\,1-2s}|\psi\rangle .
\end{equation}
Equivalently, $F_sS_{\rm full}F_s=S_{\rm full}^{\dagger}$ on that sector.
Hence
\begin{equation}
 J_{\rm qd}^{\dagger}=J_{\rm qd},
 \qquad
 J_{\rm qd}^{2}=I
 \quad\text{for}\quad \xi\in\{0,1,2\},\ s\in\{0,1\}.
\label{eq:qd-J-involution}
\end{equation}
Because $F_s|G_{\xi s}\rangle=|G_{\xi s}\rangle$,
\begin{equation}
 (\langle0|\otimes I)U_{\rm qd}(|0\rangle\otimes I)
 =\frac1{N_\square}\sum_x
 \langle G_{\xi s}|F_sS_{\square}^{(x)}|G_{\xi s}\rangle=A,
\label{eq:qd-J-projection}
\end{equation}
so the Hermitian extension changes neither the encoded block nor the cost of Proposition~\ref{prop:address}.

Note that no global involution is asserted on unused type levels $\xi\notin\{0,1,2\}$,
where the circuit may be completed arbitrarily.

By Eq.~\eqref{eq:controlled-query-factorisation} we require $J_{\rm qd}$ to be controlled by the QSP ancilla $c_{\mathrm{QSP}}$,
i.e. $\mathcal C_{c_{\mathrm{QSP}}}(J_{\rm qd})$,
so the pair $F_sS_{\rm full}$ acts as written when $c_{\mathrm{QSP}}=1$ and as the identity when $c_{\mathrm{QSP}}=0$.

The SELECT construction depends on the signed exponent $g$ through the exponents $h_j=g f_j(\xi)$ of Eq.~\eqref{eq:selector-exponents},
one for each unary-iteration pass.
To enable the full SELECT oracle with the QSP ancilla $c_{\mathrm{QSP}}$,
we form the signed exponent
\begin{equation}
\label{eq:qd-enabled-exponent}
a=c_{\mathrm{QSP}}g
\end{equation}
with one qudit Toffoli,
and use $a$ wherever the direct construction uses $g$.
In particular,
\begin{equation}
\label{eq:qd-controlled-products}
u=a\xi,\qquad v=u\xi=a\xi^2,
\end{equation}
after which the three SELECT passes are unchanged,
with $a$ in place of $g$.

The same qudit $a$ also controls the sign complement $F_s$, and Clifford updates
\begin{equation}
\label{eq:qd-controlled-sign}
g\longmapsto g-2a=(1-2c_{\mathrm{QSP}})g,
\qquad
s\longmapsto s+a
\end{equation}
are the identity for $c_{\mathrm{QSP}}=0$ and implement $F_s$ for $c_{\mathrm{QSP}}=1$.
Thus controlling the Hermitian extension introduces no additional non-Clifford operation.

Relative to the direct query of Proposition~\ref{prop:address},
the only new non-Clifford operation is therefore the Toffoli required to produce $a=c_{\mathrm{QSP}}g$.
Hence
\begin{equation}
\label{eq:qd-controlled-query-cost}
C_{\mathcal C(U)}^{\rm qd}
=3+3(N_\square-1)
=3N_\square
\end{equation}
qudit Toffolis,
requiring an additional work qudit $a$,
while the rotation count remains the same.
The register $v$ is erased first by Lemma~\ref{lem:temporary-product}, since its factors $u$ and $\xi$ remain available.
The register $u$ is then erased by the same procedure, since its factors $a$ and $\xi$ remain available.
After the sign update in Eq.~\eqref{eq:qd-controlled-sign}, the controlled-exponent register $a$ is erased by Lemma~\ref{lem:controlled-negation},
with $c=c_{\mathrm{QSP}}$ and the lemma's current $r$ register identified with $g$.
The updates in Eq.~\eqref{eq:qd-controlled-sign} preserve the defining relation $g=1-2s$ between the post-update values of $g$ and $s$.
Once $a$ has been erased, the inverse of the Clifford preparation that formed $g$ from $s$ therefore returns the $g$ work qudit to $|0\rangle$.
This returns the controlled-query ancillae to $|0\rangle$ without any additional non-Clifford operation.

\paragraph{Qubit Construction}
For the oracle $S_{\rm qb}$ of Eq.~\eqref{eq:qb-select},
the existing sign bit is prepared in $|+\rangle_s$ and exchanges each word with its adjoint.
Thus
\begin{equation}
 X_sS_{\rm qb}X_s=S_{\rm qb}^{\dagger},
\label{eq:qb-sign-adjoint}
\end{equation}
we can define the qubit block encoding by
\begin{equation}
 J_{\rm qb}=X_sS_{\rm qb},\qquad
 U_{\rm qb}=(\PREP_{\rm qb}^{\dagger}\otimes I)J_{\rm qb}
 (\PREP_{\rm qb}\otimes I).
\label{eq:qb-J}
\end{equation}
Equation~\eqref{eq:qb-sign-adjoint} gives
\begin{align}
 J_{\rm qb}^{\dagger}=S_{\rm qb}^{\dagger}X_s
 &=X_sS_{\rm qb}=J_{\rm qb},\nonumber\\
 J_{\rm qb}^{2}&=X_sS_{\rm qb}X_sS_{\rm qb}=I.
\label{eq:qb-J-involution}
\end{align}
Moreover, $X_s|\chi_{\rm qb}\rangle=|\chi_{\rm qb}\rangle$ by Eq.~\eqref{eq:qb-index-state}, and therefore
\begin{equation}
\begin{split}
 (\langle0|\otimes I)U_{\rm qb}(|0\rangle\otimes I)
 &=\langle\chi_{\rm qb}|X_sS_{\rm qb}|\chi_{\rm qb}\rangle\\
 &=\langle\chi_{\rm qb}|S_{\rm qb}|\chi_{\rm qb}\rangle=A.
\end{split}
\label{eq:qb-J-projection}
\end{equation}
Again, this construction adds no additional non-Clifford cost to that of Proposition~\ref{prop:qubit-baseline}.

Conditioning $X_s$ on $c_{\mathrm{QSP}}$ gives a CNOT and therefore introduces no non-Clifford cost.
The control on $S_{\rm qb}$ can be incorporated directly into the unary iteration.
In the direct construction,
the initial unary-iteration controls are $q_{b-1}$ and $\bar q_{b-1}$.
In the controlled construction the corresponding enabled controls are instead held successively on one clean work bit $c_{\rm en}$ as
\begin{equation}
\begin{split}    
\label{eq:qb-enable}
c_{\rm en}&=c_{\mathrm{QSP}}\wedge q_{b-1},
\\
c_{\rm en}'&=c_{\mathrm{QSP}}\oplus c_{\rm en}
=c_{\mathrm{QSP}}\wedge\bar q_{b-1}.
\end{split}
\end{equation}
The remainder of the unary iteration and the local SELECT circuit are unchanged.
If $c_{\mathrm{QSP}}=0$, both initial controls vanish,
so all subsequently generated unary-iteration indicators $f_x$ vanish and SELECT is disabled.
If $c_{\mathrm{QSP}}=1$, the initial controls are $q_{b-1}$ and its complement,
so ordinary unary iteration is recovered.

The controls and arithmetic operations are also unchanged,
giving
\begin{equation}
\label{eq:qb-controlled-query-cost}
C_{\mathcal C(U)}^{\rm qb}
=\Bigl(\tfrac{59}{2}m_q+5\Bigr)N_\square-1 .
\end{equation}
The rotation count remains $2$,
and the only additional ancilla is the work bit $c_{\rm en}$.

\subsection{Reflection about the index-register zero state}
\label{sec:signal-reflection}

The two index-register zero projectors are
\begin{equation}
\begin{aligned}
\Pi_0^{\rm qd}
&=
|0^b,0,0\rangle_{\mathrm{idx}}\!\langle0^b,0,0|_{\mathrm{idx}}
\otimes I,
\\
\Pi_0^{\rm qb}
&=
|0^b,0,0,0\rangle_{\mathrm{idx}}\!\langle0^b,0,0,0|_{\mathrm{idx}}
\otimes I.
\end{aligned}
\label{eq:signal-projectors}
\end{equation}
For either construction $\eta\in\{\mathrm{qd},\mathrm{qb}\}$,
we can define $\mathcal R_\eta=2\Pi_0^\eta-I$,
where the identity acts on the physical links and any clean ancillae.

The QSP ancilla $c_{\mathrm{QSP}}$ of Sec.~\ref{sec:qsp-convention} is external to the index-register zero projector,
so the required operation is
\begin{equation}
\mathcal C_{c_{\mathrm{QSP}}}(\mathcal R_\eta)
=
|0\rangle\!\langle0|_{c_{\mathrm{QSP}}}\otimes I
+
|1\rangle\!\langle1|_{c_{\mathrm{QSP}}}\otimes\mathcal R_\eta .
\label{eq:controlled-signal-reflection}
\end{equation}

\paragraph{Qudit reflection.} 
The qudit index register contains the $b$ plaquette-index qudits, the type qudit $\xi$, and the sign qudit $s$.
The plaquette-index and sign registers are binary-valued,
so the indicator for $q=0$ is the Clifford map $1-q$.
The type register $\xi$ is ternary-valued,
and Corollary~\ref{cor:type-zero-indicator} gives the indicator $z_\xi=(1-\xi)(1-\xi/2)$ of Eq.~\eqref{eq:zt}
using one qudit Toffoli on a $\CSUM$ copy of $\xi$.
Both $\PREP_{\rm full}$ and its inverse preserve the sector in which the plaquette-index and sign registers are binary-valued and $\xi\in\{0,1,2\}$,
so these indicators are exact wherever the reflection is applied.

Let $z_1,\ldots,z_{b+2}$ denote the indicators of the $b+2$ registers comprising the index register.
Together with the QSP ancilla $c_{\mathrm{QSP}}$,
they define
\begin{equation} 
f_0 
= 
c_{\mathrm{QSP}}\prod_{j=1}^{b+2}z_j . 
\label{eq:qd-controlled-zero-flag} 
\end{equation} 
Accumulating the $b+3$ factors into $f_0$ therefore requires $b+2$ qudit Toffolis.

The indicator $f_0=1$ when $c_{\mathrm{QSP}}=1$ and the index register lies in the support of $\Pi_0^{\rm qd}$.
Before applying the phase, we apply the Clifford update $f_0\mapsto f$, where
\begin{equation} 
f 
= 
c_{\mathrm{QSP}}-f_0 
= 
c_{\mathrm{QSP}}\left(1-\prod_{j=1}^{b+2}z_j\right). 
\label{eq:qd-controlled-reflection-flag} 
\end{equation} 
Thus $f=1$  when $c_{\mathrm{QSP}}=1$ and the index register lies outside the support of $\Pi_0^{\rm qd}$.
Because $f$ is confined to $\operatorname{span}\{|0\rangle,|1\rangle\}$,
we can use one embedded $SU(2)$ rotation to apply a relative minus sign to the $f=1$ component.

The partial-product chain is erased in reverse order by the measurement-based uncomputation procedure of Lemma~\ref{lem:temporary-product},
so that the two factors of each measured temporary product remain available for the feed-forward correction.
The  factors used to construct $z_\xi$ are then regenerated from $\xi$ using the same Clifford operations as in Corollary~\ref{cor:type-zero-indicator}.
After the corresponding measurement-based uncomputation correction, those Clifford operations are reversed.
The temporary copy used to construct $z_\xi$ has already been returned to a clean state before the partial-product chain is formed,
so it can be reused with the existing reflection ancillae.

We therefore require $b+2$ qudit Toffolis for the product and one for $z_\xi$.
Hence
\begin{equation} 
C_{c_{\mathrm{QSP}}\mathcal R}^{\rm qd} 
= 
(b+2)+1 
= 
b+3, 
\qquad 
R_{c_{\mathrm{QSP}}\mathcal R}^{\rm qd}=1. 
\label{eq:qd-controlled-reflection-ledger} 
\end{equation}

\paragraph{Qubit reflection.}
The qubit index register contains the $b$ plaquette-index bits and the three label bits $(\sigma,\mu,s)$.
Applying $X$ to each of these $b+3$ bits replaces it in place by its zero indicator.
Let $z_1,\ldots,z_{b+3}$ denote the resulting indicators.
Together with the QSP ancilla,
they are combined into a work bit
\begin{equation}
f_0
=
c_{\mathrm{QSP}}\prod_{j=1}^{b+3}z_j ,
\label{eq:qb-controlled-zero-flag}
\end{equation}
requiring $b+3$ temporary logical ANDs.

The indicator $f_0=1$ when $c_{\mathrm{QSP}}=1$ and the index register lies in the support of $\Pi_0^{\rm qb}$.
We apply the CNOT/XOR update $f_0\mapsto f$, where
\begin{equation}
f
=
c_{\mathrm{QSP}}\oplus f_0
=
c_{\mathrm{QSP}}\left(1-\prod_{j=1}^{b+3}z_j\right)
\label{eq:qb-controlled-reflection-flag}
\end{equation}
Then $f$ equals one for $c_{\mathrm{QSP}}=1$ outside the support of $\Pi_0^{\rm qb}$.
Applying a Pauli $Z$ to $f$ therefore applies the phase when $c_{\mathrm{QSP}}=1$ and the index register is not in the all-zero state.

The $b+3$ temporary ANDs are computed once and erased at no $T$ cost by measurement-based uncomputation,
giving
\begin{equation}
C_{c_{\mathrm{QSP}}\mathcal R}^{\rm qb}
=
b+3,
\qquad
R_{c_{\mathrm{QSP}}\mathcal R}^{\rm qb}=0.
\label{eq:qb-controlled-reflection-ledger}
\end{equation}

\subsection{Total Cost}
\label{sec:walk-assembly}

Since $W_\eta=\mathcal R_\eta U_\eta$, one $V_\phi$ consists of
\begin{equation}
\label{eq:layer-decomposition}
\begin{gathered}
 \mathcal C_{c_{\mathrm{QSP}}}(U_\eta)
 ,\qquad
 \mathcal C_{c_{\mathrm{QSP}}}(\mathcal R_\eta),
\end{gathered}
\end{equation}
and the two QSP phase rotations.
The two endpoint copies of the basis change $\mathcal B_{c_{\mathrm{QSP}}}$ introduced in Sec.~\ref{sec:qsp-convention} are Clifford in the qubit construction.
In the qudit construction the embedded $R_Y^{(0,1)}(\pi/2)$ is not Clifford,
but only two such basis changes occur in the entire QSP algorithm,
so we omit this $O(1)$ contribution from the total cost.

For the resource count per QSP layer,
we count the two QSP phase rotations in each $V_\phi$,
giving $2q_W$ rotations in either construction.
In a compiled sequence,
adjacent phase rotations can be merged,
reducing this contribution to $q_W+1$.
We use $2q_W$ as a conservative count and apply the same convention to both constructions.

\begin{proposition}
\label{prop:walk}
For either pair $(U,\Pi_0)=(U_{\rm qd},\Pi_0^{\rm qd})$ or $(U_{\rm qb},\Pi_0^{\rm qb})$,
on the invariant subspace defined by $\Pi_0$ we have
\begin{equation}
\label{eq:signal-identities}
 \Pi_0U\Pi_0=A\Pi_0,\qquad U^2\Pi_0=\Pi_0.
\end{equation}
With $W=(2\Pi_0-I)U$,
each eigenvalue $a_j$ of $A$ generates the invariant block
\begin{align}
\label{eq:walk-matrix}
 W_j&=\begin{pmatrix}a_j&\sqrt{1-a_j^2}\\[2pt]
 -\sqrt{1-a_j^2}&a_j\end{pmatrix}
 =e^{+i\theta_jY},\nonumber\\
 \cos\theta_j&=a_j=-\frac{E_j}{\lambda}.
\end{align}
With this, one application of $V_\phi$ or $V_\phi^{\dagger}$ of Eq.~\eqref{eq:controlled-walk} has the respective costs
\begin{align}
\label{eq:address-step}
 C_{\rm step}^{\rm qd}&=3N_{\square}+b+3,&
 R_{\rm step}^{\rm qd}&=2b+9,\nonumber\\
 n_{\rm log}^{\rm qd}&=2N_{\square}+2b+7,&&\\
\label{eq:qubit-step}
 C_{\rm step}^{\rm qb}&=\Bigl(\tfrac{59}{2}m_q+5\Bigr)N_{\square}+b+2,&
 R_{\rm step}^{\rm qb}&=4,\nonumber\\
n_{\rm log}^{\rm qb}&=2N_{\square}m_q+2b+4m_q+9.&&
\end{align}
\end{proposition}

\begin{proof}
Equations~\eqref{eq:qd-J-projection} and~\eqref{eq:qb-J-projection} establish
$\Pi_0U\Pi_0=A\Pi_0$ for the two constructions,
while Eqs.~\eqref{eq:qd-J-involution} and~\eqref{eq:qb-J-involution},
conjugated by the corresponding PREPARE oracles,
establish $U^2\Pi_0=\Pi_0$.

The qudit construction's controlled query costs $3N_\square$ qudit Toffolis by Eq.~\eqref{eq:qd-controlled-query-cost}
and the controlled reflection costs $b+3$ by Eq.~\eqref{eq:qd-controlled-reflection-ledger}.
With $2b+6$ $SU(2)$ rotations for $\PREP_{\rm full}$ and its inverse,
one for the reflection phase,
and the QSP layer's two phase rotations,
the total qudit cost is therefore
\begin{align*}
 C_{\rm step}^{\rm qd}&=3N_\square+(b+3)=3N_\square+b+3,\\
 R_{\rm step}^{\rm qd}&=(2b+6)+1+2=2b+9,
\end{align*}
  
For the qubit construction,
Eq.~\eqref{eq:qb-controlled-query-cost} and Eq.~\eqref{eq:qb-controlled-reflection-ledger} give
\begin{align*}
 C_{\rm step}^{\rm qb}
 &=\Bigl[\Bigl(\tfrac{59}{2}m_q+5\Bigr)N_\square-1\Bigr]+(b+3)\\
 &=\Bigl(\tfrac{59}{2}m_q+5\Bigr)N_\square+b+2,\\
 R_{\rm step}^{\rm qb}&=2+0+2=4,
\end{align*}
where the rotations are the two of $\PREP_{\rm qb}$ and its inverse and the two QSP phases.
 
Eq.~\eqref{eq:address-be} gives the number of qudits used for the qudit block encoding,
to which we add the QSP ancilla $c_{\mathrm{QSP}}$ and the work qudit $a$ of Eq.~\eqref{eq:qd-enabled-exponent},
hence $n_{\rm log}^{\rm qd}=n_{\rm BE}^{\rm qd}+2=2N_\square+2b+7$.
For the qubit construction,
the $b+3$ cleaned controlled-query work bits are reused for the controlled reflection.
Adding the work bit $c_{\rm en}$ of Eq.~\eqref{eq:qb-enable}
and the QSP ancilla $c_{\mathrm{QSP}}$
to the block-encoding allocation gives the count in Eq.~\eqref{eq:qubit-step}.
\end{proof}

\section{Higgs matter}
\label{sec:higgs-matter}

The construction above relies on the fact that every term in $H$ is a generalised-Pauli string.
We now extend the theory by placing one fixed-length $d$-level Higgs matter degree of freedom on each site,
with $X_x^{(m)}$ and $Z_x^{(m)}$ defined in the same convention as Eq.~\eqref{eq:weyl}.
The gauge--Higgs Hamiltonian is ~\cite{FradkinShenker1979,Nyhegn2021}
\begin{align}
H_{\rm GH}={}&-\Gamma\sum_{x,\mu=1,2}
 (X_{x,\mu}+X_{x,\mu}^{\dagger})-K\sum_x(B_x+B_x^\dagger)
 \notag\\
&-\kappa\sum_{x,\mu=1,2}(C_{x,\mu}+C_{x,\mu}^{\dagger})
-h\sum_x(X_x^{(m)}+X_x^{(m)\dagger}),
\label{eq:hm-hamiltonian}
\end{align}
where, for $\mu\in\{1,2\}$, the gauge-covariant hopping word is given by
\begin{equation}
C_{x,\mu}=Z_x^{(m)\dagger}Z_{x,\mu}Z_{x+\hat\mu}^{(m)},
\end{equation}
and the local gauge-transformation generator is
\begin{equation}
G_x=X_x^{(m)}X_{x,1}X_{x,2}X_{x-\hat1,1}^{\dagger}X_{x-\hat2,2}^{\dagger}.
\label{eq:hm-gauss}
\end{equation}
$G_x$ extends the pure-gauge $A_x$ of Sec.~\ref{sec:setup} by the onsite matter factor.
The pure-gauge terms commute with $G_x$ as before,
while for $C_{x,\mu}$ the phases from the matter and link operators cancel at the two endpoints.
Hence $[H_{\rm GH},G_x]=0$ for every $x$.

The additional matter terms are again generalised-Pauli strings.
Their action on the qudit system register can therefore be implemented using the same generalised Clifford operations as in Sec.~\ref{sec:qudit-be}.
However we must change the LCU decomposition,
as PREPARE must include the additional coefficients,
while SELECT must distinguish the additional matter terms.

Using the same decomposition as Sec.~\ref{sec:local},
we assign the two outgoing hopping terms $C_{x,1}$ and $C_{x,2}$
and the onsite matter term $X_x^{(m)}$ to the cell at $x$.
Together with the two outgoing electric terms and $B_x$,
each cell then contains six unsigned words,
with
\begin{equation}
\lambda_\square=4\Gamma+2K+4\kappa+2h,
\qquad
\lambda=N_\square\lambda_\square .
\label{eq:hm-lambda}
\end{equation}

\paragraph{Qudit Construction}
The six unsigned words can be labelled using the ternary type $\xi$ of Sec.~\ref{sec:qudit-be} and one additional binary label $c$,
with
\begin{equation}
\begin{array}{c|ccc}
 &\xi=0&\xi=1&\xi=2\\ \hline
c=0&X_{\ell_1}&X_{\ell_4}&B_x\\
c=1&C_{x,1}&C_{x,2}&X_x^{(m)}
\end{array}
\equiv V_{x,c,\xi}.
\label{eq:hm-word-table}
\end{equation}
The sign label $s$ is unchanged and selects $V_{x,c,\xi}^{\,g(s)}$,
with $g(s)=1-2s$ as in Eq.~\eqref{eq:sign-value}.
PREPARE assigns amplitude $\sqrt{\alpha_{c\xi}/\lambda_\square}$ to each value of $s$,
where
\begin{equation}
(\alpha_{00},\alpha_{01},\alpha_{02})
=(\Gamma,\Gamma,K),
\qquad
(\alpha_{10},\alpha_{11},\alpha_{12})
=(\kappa,\kappa,h).
\end{equation}

Here $c=0$ selects gauge-sector words,
while $c=1$ selects matter-sector words.
The SELECT construction of Secs.~\ref{sec:primitives} and~\ref{sec:qudit-be} then applies with $c$ appended to the unary-iteration circuit.
The two temporary products again give $h_j=g f_j(\xi)$,
so the three type passes are unchanged apart from now iterating over the $2N_\square$ values of $(c,x)$.
The block-encoding  cost is therefore
\begin{equation}
C_{\rm BE}^{\rm qd}
=2+3(2N_\square-1)
=6N_\square-1,
\label{eq:hm-qudit-query}
\end{equation}
The modified PREPARE and the corresponding signal reflection are given in Appendix~\ref{app:higgs-matter-circuits}.
One QSP layer consequently has
\begin{align}
C_{\rm step}^{\rm qd}&=6N_\square+b+5,
&&
R_{\rm step}^{\rm qd}&=2b+13,
\notag\\[-2pt]
n_{\rm log}^{\rm qd}&=3N_\square+2b+9.&&
\label{eq:hm-qudit-layer}
\end{align}

\begin{figure*}[!t]
\centering
\includegraphics[width=0.98\textwidth]{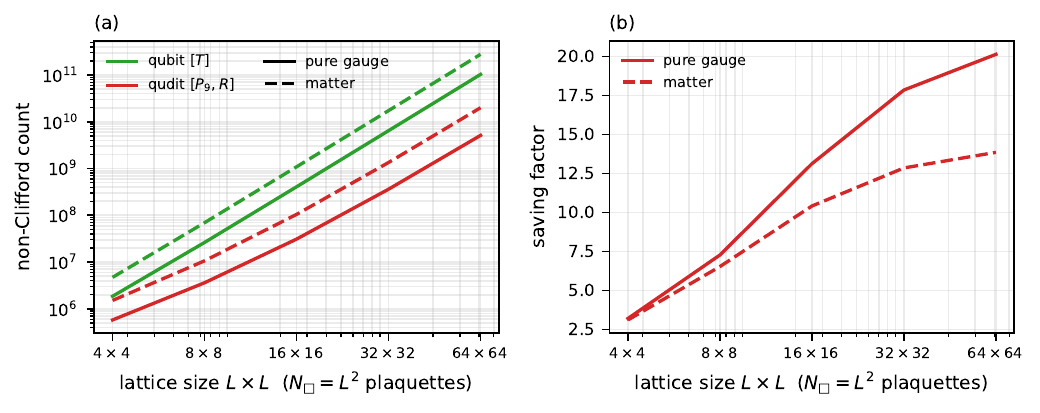}
\caption{\label{fig:qutrit-results}
Full-evolution non-Clifford cost for the qutrit ($d=3$) and qubit constructions as a function of lattice size,
with $N_\square=L^2$,
for the pure-gauge and fixed-length-matter cases.
The benchmark uses $\Gamma=K=t=1$,
$\epsilon_{\rm sim}=10^{-3}$,
and $\kappa=h=1$ for the matter benchmark,
with the degree of Eq.~\eqref{eq:qsp-degree} and the error allocation of Eq.~\eqref{eq:error-allocation}
and the pure-gauge and matter normalisations of Eqs.~\eqref{eq:A-lambda} and~\eqref{eq:hm-lambda}.
(a) Total synthesised non-Clifford cost for the complete QSP implementation of the real-time evolution.
The qubit construction uses four $T$ gates per Toffoli
and the single-qubit rotation-synthesis model of Eq.~\eqref{eq:rotation-fit},
while the qutrit construction uses four $P_9$ gates per qudit Toffoli
and the $R_{\rm met}$ synthesis model of Eq.~\eqref{eq:qutrit-rotation-fit}.
Solid lines are pure gauge and dashed lines are matter.
(b) Saving factor,
defined as the qubit cost divided by the qutrit cost,
for each Hamiltonian.
}\end{figure*}

\paragraph{Qubit Construction}
For the qubit construction,
each matter degree of freedom is stored in an $m_q=\lceil\log_2d\rceil$-qubit register,
and we use the same arithmetic primitives as in Sec.~\ref{sec:qubit-baseline}.
The onsite term $X_x^{(m)}$ is another modular shift
and is implemented using the $\operatorname{MADD}_d$ routine of Sec.~\ref{sec:qb-electric}.
The hopping term $C_{x,\mu}$ is diagonal in the $Z$ basis
and is implemented using the same phase-gradient state $|\mathrm{PG}_d\rangle$ and sign-reversal controlled-SWAP construction used for the plaquette term in Sec.~\ref{sec:qb-magnetic}.

The additional gauge--matter label requires further temporary logical ANDs to select the electric, onsite, plaquette,
and hopping branches,
together with additional controlled-SWAPs to place the link and matter registers at the required inputs of the same arithmetic blocks.
The resulting SELECT uses six temporary logical ANDs per cell.
The modified PREPARE and its inverse contribute six single-qubit rotations per query.
Using the cost of measurement-based uncomputation for $\operatorname{MADD}_d$ adopted in Sec.~\ref{sec:qubit-baseline},
the costs are
\begin{align}
C_{\rm BE}^{\rm qb}&=
 \left(\frac{79}{2}m_q+7\right)N_\square-1,
\notag\\
C_{\rm step}^{\rm qb}&=
 \left(\frac{79}{2}m_q+7\right)N_\square+b+3,
&
R_{\rm step}^{\rm qb}&=8,
\label{eq:hm-qubit-layer}\\[-2pt]
n_{\rm log}^{\rm qb}&=3N_\square m_q+2b+5m_q+11.&&
\notag
\end{align}
The full construction and ancilla count are given in Appendix~\ref{app:higgs-matter-circuits}.

Each additional word occurs with its adjoint at the same LCU weight,
so the sign-label Hermitian extension of Sec.~\ref{sec:hermitian-query} applies unchanged.
The QSP-layer costs therefore scale as
\begin{equation}
C_{\rm step}^{\rm qd}=\Theta(N_\square),
\qquad
C_{\rm step}^{\rm qb}=\Theta(N_\square\log d).
\label{eq:hm-scaling}
\end{equation}
The complete-evolution qubit-to-qudit cost ratio remains $\Theta(\log d)$ at fixed lattice size.

\section{Resource Comparison}
\label{sec:comparison}

In the following,
we compare the qubit and qudit constructions for both the pure-gauge and matter Hamiltonians.
For each Hamiltonian,
the qudit and qubit constructions use the same $q_W$, 
 established in Sec.~\ref{sec:qsp-convention}.
A full evolution cost thus differs in the cost of one QSP layer and in the number of rotations.
In addition to the non-Clifford costs, we compare the total
number of logical registers, including both the system and
ancillary registers.

We divide the target simulation error equally between
the QSP approximation and rotation synthesis,
\begin{equation}
\label{eq:error-allocation}
\epsilon_{\rm QSP}=\epsilon_{\rm syn}
=\frac{\epsilon_{\rm sim}}{2}.
\end{equation}

For an evolution containing $R_{\rm evo}$ arbitrary rotations,
we assign each rotation an error tolerance of
$\epsilon_{\rm syn}/R_{\rm evo}$.
By the triangle inequality, the total error from these rotations
is then at most $\epsilon_{\rm syn}$.
Since $R_{\rm evo}$ increases with $q_W$,
the required accuracy of each rotation becomes tighter
for longer evolution times.
We measure the channel error in half diamond distance,
so for unitary synthesis, the same tolerance in operator norm
is sufficient.
We assume the remaining operations are exact.

Our LCU constructions encode $A=-H/\lambda$ exactly,
and therefore introduce no separate approximation
to the Hamiltonian.
If instead the block encoding represented a Hermitian
operator $\widetilde A$, with
$\|\widetilde A-A\|\leq\delta_A$,
the resulting evolution error would be bounded by
$\tau\delta_A$ at the same normalisation
$\lambda$~\cite{spagnoli2026nuclear}.
To maintain a fixed error as the evolution time increases,
$\delta_A$ would therefore need to decrease as $1/|t|$.
This additional error is absent in our construction,
since the errors from synthesising the block-encoding rotations
are already included in $\epsilon_{\rm syn}$.

In the pure gauge case,
at arbitrary $q_W$,
 Proposition~\ref{prop:walk} gives
\begin{equation}
\label{eq:rotation-totals}
\begin{aligned}
R_{\rm evo}^{\rm qd}&=q_W R_{\rm step}^{\rm qd}=q_W(2b+9),\\
R_{\rm evo}^{\rm qb}&=q_W R_{\rm step}^{\rm qb}=4q_W .
\end{aligned}
\end{equation}
For matter, write $q_W^{\rm hm}$ for the query count with its corresponding normalisation.
The corresponding rotation counts per QSP layer from Sec.~\ref{sec:higgs-matter} give
\begin{equation}
R_{{\rm evo},{\rm hm}}^{\rm qd}=q_W^{\rm hm}(2b+13),
\qquad
R_{{\rm evo},{\rm hm}}^{\rm qb}=8q_W^{\rm hm} .
\end{equation}
Thus the per-rotation tolerances are $\epsilon_{\rm syn}/R_{\rm evo}^{\rm qd}$ and $\epsilon_{\rm syn}/R_{\rm evo}^{\rm qb}$ for pure gauge,
and $\epsilon_{\rm syn}/R_{{\rm evo},{\rm hm}}^{\rm qd}$ and $\epsilon_{\rm syn}/R_{{\rm evo},{\rm hm}}^{\rm qb}$ for matter.

Both numerical comparisons use $\Gamma=K=1$, $t=1$,
and $\epsilon_{\rm sim}=10^{-3}$,
with $\kappa=h=1$ for matter
and $q_W$ from Eq.~\eqref{eq:qsp-degree} with the corresponding $\lambda$ for each Hamiltonian.
At $N_\square=1024$, the degrees are $12317$ for pure gauge and $24605$ for matter.
We evaluate these costs using the compilation and rotation-synthesis models specified in Sec~\ref{sec:setup}.

For $d=3$, explicit qutrit compilation and rotation-synthesis models are available in terms of the native $P_9$ and $R_{\rm met}$ resources.
For arbitrary prime $d>3$, no comparable embedded-rotation synthesis fit is available,
so the numerical comparison uses the proxy specified in Sec~\ref{sec:setup}.

\begin{table*}[!t]
\caption{\label{tab:prime-results}
Representative pure-gauge full-evolution costs for the qudit and qubit constructions at prime $d>3$,
with $\Gamma=K=t=1$,
$\epsilon_{\rm sim}=10^{-3}$,
and $N_\square=L^2$,
with the degree of Eq.~\eqref{eq:qsp-degree} and the error allocation of Eq.~\eqref{eq:error-allocation}
and the pure-gauge normalisation of Eq.~\eqref{eq:A-lambda}.
The ``qudit'' and ``qubit'' columns give the complete logical non-Clifford counts in Toffolis
under the compilation and rotation-synthesis model of Sec.~\ref{sec:setup}.
The column ``qb/qd'' is the ratio of the qubit to qudit non-Clifford cost,
and ``reg.'' is the corresponding ratio of  logical-register sizes.
}\centering
\begin{ruledtabular}
\begin{tabular}{cccccc}
$L\times L$ & $d$ & qudit & qubit & qb/qd & reg.\\
\colrule
$8\times8$ & $5$ & $\sci{5.21}{5}$ & $\sci{9.59}{6}$ & $18.4$ & $2.84$ \\
$32\times32$ & $5$ & $\sci{8.08}{7}$ & $\sci{2.36}{9}$ & $29.2$ & $2.98$ \\
$32\times32$ & $17$ & $\sci{8.08}{7}$ & $\sci{3.85}{9}$ & $47.6$ & $4.96$ \\
$32\times32$ & $37$ & $\sci{8.08}{7}$ & $\sci{4.59}{9}$ & $56.8$ & $5.95$ \\
$64\times64$ & $97$ & $\sci{1.23}{9}$ & $\sci{8.52}{10}$ & $69.1$ & $6.98$ \\

\end{tabular}
\end{ruledtabular}
\end{table*}

Each qutrit Toffoli gives four $P_9$ gates,
while each structural qubit Toffoli gives four $T$ gates.
Embedded qutrit and qubit rotations contribute their respective synthesised rotation counts.
The resulting complete-evolution native non-Clifford counts used in Fig.~\ref{fig:qutrit-results} are
\begin{equation*}
\begin{aligned}
N_{\rm native}^{\rm qt}
 &=4q_W\,\bigl.C_{\rm step}^{\rm qd}\bigr|_{d=3}
 +R_{\rm evo}^{\rm qd}C_R^{\rm qt}\!\left(\frac{\epsilon_{\rm syn}}{R_{\rm evo}^{\rm qd}}\right),\\
N_{\rm native}^{\rm qb}
 &=4q_W C_{\rm step}^{\rm qb}
 +R_{\rm evo}^{\rm qb}C_R^{\rm qb}\!\left(\frac{\epsilon_{\rm syn}}{R_{\rm evo}^{\rm qb}}\right).
\end{aligned}
\end{equation*}
The matter comparison uses the same native accounting with the matter costs per QSP layer and rotation counts stated above.

At $N_\square=1024$, the native-count saving is $17.9\times$ for pure gauge and $12.9\times$ with matter (Fig.~\ref{fig:qutrit-results}),
and the pure-gauge logical register is $1.99\times$ smaller.
For pure gauge, the native-count saving grows with lattice size,
from $3.2\times$ at $N_\square=16$ towards the SELECT-dominated limit $(\tfrac{59}{2}m_q+5)/3=64/3\simeq21.3$ at $m_q=2$.

For prime $d>3$, 
we can state the general 
resource counts for a fixed standard-QSP sequence as follows.

\begin{corollary}
\label{cor:separation}
Let $q_W$ be the number of QSP layers in
a fixed standard-QSP sequence implementing
an admissible polynomial $P_D(A)$ of degree $D$,
with $q_W=2D$ under the convention of
Sec.~\ref{sec:qsp-convention}.
For prime $d>3$ and a total rotation-synthesis
error budget $\epsilon_{\rm syn}$, the corresponding
non-Clifford costs in Toffoli-equivalent units are
\begin{align}
\label{eq:full-costs}
 N_{\rm Toff}^{\rm qd}
 &=q_W\,(3N_{\square}+b+3)\nonumber\\
 &\quad+R_{\rm evo}^{\rm qd}\,w_R^{\rm qd}(R_{\rm evo}^{\rm qd},\epsilon_{\rm syn}),\nonumber\\
 N_{\rm Toff}^{\rm qb}
 &=q_W\,\Bigl[\Bigl(\tfrac{59}{2}m_q+5\Bigr)N_{\square}+b+2\Bigr]
 \nonumber\\
 &\quad+R_{\rm evo}^{\rm qb}\,w_R^{\rm qb}(R_{\rm evo}^{\rm qb},\epsilon_{\rm syn})
\end{align}
with the register sizes of Proposition~\ref{prop:walk},
and the per-rotation synthesis costs $w_R^{\rm qd}$
and $w_R^{\rm qb}$  defined in
Eq.~\eqref{eq:wR}.

For matter,
with $q_W^{\rm hm}$ denoting the number of
layers in an analogous standard-QSP polynomial transformation
of the normalised Higgs-matter Hamiltonian,
the corresponding costs are
\begin{align}
\label{eq:hm-full-costs}
 N_{\rm Toff,hm}^{\rm qd}
 &=q_W^{\rm hm}\,(6N_{\square}+b+5)\nonumber\\
 &\quad+R_{{\rm evo},{\rm hm}}^{\rm qd}\,w_R^{\rm qd}(R_{{\rm evo},{\rm hm}}^{\rm qd},\epsilon_{\rm syn}),\nonumber\\
 N_{\rm Toff,hm}^{\rm qb}
 &=q_W^{\rm hm}\,\Bigl[\Bigl(\tfrac{79}{2}m_q+7\Bigr)N_{\square}+b+3\Bigr]\nonumber\\
 &\quad+R_{{\rm evo},{\rm hm}}^{\rm qb}\,w_R^{\rm qb}(R_{{\rm evo},{\rm hm}}^{\rm qb},\epsilon_{\rm syn}).
\end{align}
\end{corollary}

The comparison is more model-dependent,
as discussed in Sec.~\ref{sec:setup}.
In Appendix~\ref{app:prefactor} we consider our assumptions
and analyse the effects of the qudit advantage with differing rotation-synthesis sensitivities.

\begin{figure}[!t]
\centering
\includegraphics[width=0.98\columnwidth]{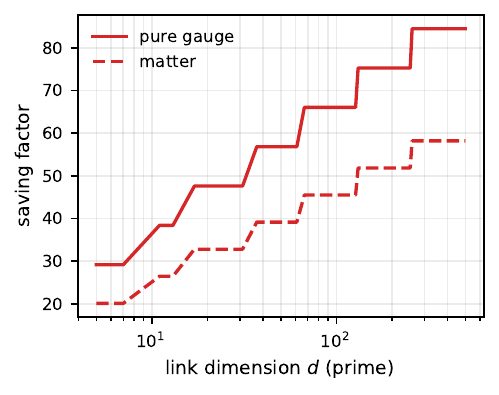}
\caption{\label{fig:prime-results}
Qubit-to-qudit saving factor for the complete logical time evolution as a function of prime link dimension $d$ on a $32\times32$ lattice.
The benchmark uses $\Gamma=K=t=1$,
$\epsilon_{\rm sim}=10^{-3}$,
and $\kappa=h=1$ for fixed-length matter,
with the degree of Eq.~\eqref{eq:qsp-degree} and the error allocation of Eq.~\eqref{eq:error-allocation}
and the corresponding normalisation for each Hamiltonian from Eqs.~\eqref{eq:A-lambda} and~\eqref{eq:hm-lambda}.
Solid lines are pure gauge and dashed lines are matter.
}\end{figure}

Table~\ref{tab:prime-results} shows we have a saving of $29.2\times$ 
and a $2.98\times$ smaller logical register at $(N_\square,d)=(1024,5)$,
rising to $69.1\times$ and $6.98\times$ at $(4096,97)$,
while, for matter, 
Table~\ref{tab:matter-results} shows a saving of
 $20.1\times$ at $(N_\square,d)=(1024,5)$.
Figure~\ref{fig:prime-results} illustrates the saving factor 
versus $d$ for a $32\times32$ lattice for the pure-gauge and matter cases.

With Eq.~\eqref{eq:qsp-degree},
$q_W=\Theta(N_\square)$ at fixed couplings, $d$, nonzero $t$ and $\epsilon_{\rm sim}$ for either Hamiltonian,
since $\tau=\lambda|t|=\Theta(N_\square)$ with the corresponding $\lambda$,
so the resulting full-evolution costs scale as $\Theta(N_\square^2)$.
At fixed $N_{\square}$, for either Hamiltonian,
the qudit cost is independent of $d$
while the qubit cost is $\Theta(\log d)$.
Hence the ratio of the qubit to qudit cost grows as $\Theta(\log d)$.
Thus, the equal qudit costs at fixed $N_\square$ in
Tables~\ref{tab:prime-results} and \ref{tab:matter-results} 
follow from the $d$-independent qudit gate counts,
whereas the qubit costs depend on $m_q=\lceil\log_2 d\rceil$ 
and therefore increase in steps as $d$ crosses powers of two,
producing the staircase in Fig.~\ref{fig:prime-results}.

The qudit construction's $R_{\rm evo}^{\rm qd}=q_W(2b+9)$ rotations,
and the matter construction's $R_{{\rm evo},{\rm hm}}^{\rm qd}=q_W^{\rm hm}(2b+13)$ rotations,
both give $\Theta(\log N_\square)$ rotations per query.
Their synthesis cost per query grows as $\Theta((\log N_\square)^2)$ at fixed simulation error,
subleading to the $\Theta(N_\square)$ SELECT cost.

We note that generalised quantum signal processing (GQSP) can approximately
halve the number of block-encoding queries required for
Hamiltonian simulation when forward and inverse walk signals
can be implemented efficiently~\cite{PhysRevA.110.012612}.
The Hermitianised SELECT constructions of
Sec.~\ref{sec:hermitian-query} permit such an implementation.
However, in our case,
since both encodings represent the same normalised Hamiltonian,
the leading query reduction is common to both constructions
and therefore leaves their leading qubit-to-qudit cost ratio
unchanged.
Hence, as our focus is the relative resource comparison,
we retain the standard-QSP convention.

\section{Conclusion}

\label{sec:conclusion}

We have constructed explicit logical qudit and qubit circuits for the real-time evolution of $(2+1)$-dimensional $\mathbb{Z}_d$ lattice gauge theory,
in both the pure-gauge and Higgs-matter cases.
In the pure gauge case,
for an $N_\square$-plaquette lattice,
the qudit block encoding has $\Theta(N_\square)$ non-Clifford Toffoli complexity,
with no leading dependence on the local dimension $d$,
whereas the qubit construction has $\Theta(N_\square\log d)$ Toffoli complexity.
We then extended the analysis to Higgs matter in the fixed-length limit
and found that the same dependence on $N_\square$ and $d$ is retained.

The difference follows from the operator structure of the Hamiltonian.
In the qudit representation,
the shift and phase operators appearing in the gauge and matter terms act directly as generalised-Pauli operations on the $d$-level registers.
In the qubit representation,
implementing the corresponding $d$-level operations requires arithmetic on $m_q=\lceil\log_2 d\rceil$-qubit registers.
Since the qudit and qubit block encodings of a given Hamiltonian realise the same normalised operator,
the sufficient standard-QSP degree gives the same $q_W$ in both constructions.
The full-evolution cost ratio therefore retains its $\Theta(\log d)$ dependence at fixed lattice size.
At $N_\square=1024$,
under the qudit-Toffoli compilation and rotation-synthesis model used in Sec.~\ref{sec:comparison},
the pure-gauge saving is $17.9\times$ for $d=3$ and $29.2\times$ for $d=5$.
With Higgs matter, the corresponding savings are $12.9\times$ and $20.1\times$.


The resource comparison made here stops at the logical-circuit level.
Fault-tolerant computation with prime-dimensional stabilizer codes is well established~\cite{Gottesman1999HigherDimFT},
and qudit topological codes, fault-tolerant decoders, and logical-gate constructions have been developed \cite{Watson2015QuditColorCodes,Watson2015QuditSurfaceDecoder}.
Magic-state distillation and state injection are known in odd prime dimensions \cite{1202.2326,1205.3104,1406.3055,1206.1598},
while compilation and synthesis results are available for both prime $d>3$
and, in considerably more detail, for qutrits \cite{heyfron2019qudit,gustafson2025qutrit,kalra2025qutrit}.
Error correction of logical qudits has also been demonstrated experimentally beyond break-even~\cite{Brock2025QuditQEC}.
However, the non-Clifford units counted here have not yet been mapped to a common physical resource metric for the qubit and qudit constructions.
Such a comparison would require consistently specified fault-tolerant implementations for both constructions,
including the error-correcting codes and decoders,
logical implementations of the respective Clifford and non-Clifford gate sets,
magic-state distillation and injection,
rotation synthesis,
and physical error models.
This, to our knowledge, has not yet been done for any qudit architecture.
Thus, future work should explore constructing fault tolerant qudit instruction set architectures 
in order to determine whether the logical advantages translate to reduced physical spacetime cost.

Relatedly,
recent work has used the gauge constraints themselves in the construction of error-correcting codes \cite{Spagnoli2024gaugecovariant,Spagnoli2026qudit,Turco:2026cte}.
In particular, Ref.~\cite{Spagnoli2026qudit} formulates prime-dimensional $Z_N$ gauge theories coupled to matter as qudit stabilizer codes,
while Ref.~\cite{Turco:2026cte} constructs binary Gauss stabilizers for Abelian $Z_N$ gauge theories with $N$ a power of two.
Combining a qudit based algorithm
with a code built from the gauge
structure would test whether the
representation reduces both
algorithmic and fault-tolerant
overhead.

The comparison made here is between a direct qudit construction and a matched, non-optimised qubit construction
under the access, gate, compilation, synthesis, and accounting models specified above.
The observed separation therefore does not establish a representation-independent optimum
over all possible qubit and qudit simulation algorithms.
Alternative constructions may yield different resource costs.
Broader complexity bounds
would help distinguish representation-dependent effects from those specific to the constructions considered here.
The present comparison also treats Clifford operations as free,
and therefore does not capture possible differences in entangling-gate count, circuit depth, or connectivity overhead,
which should be considered in full architectural comparisons.

\begin{acknowledgments}
S.G. acknowledges an STFC PhD studentship at the LIV.INNO Centre for Doctoral Training ``Innovation in Data Intensive Science''.
GNP and DK were supported by the U.S. Department of Energy, Office of Science, National Quantum Information Science Research Centers, Superconducting Quantum Materials and Systems Center (SQMS), under Contract
No.~89243024CSC000002.  

This work was produced by Fermi Forward Discovery Group, LLC under Contract No. 89243024CSC000002 with the U.S. Department of Energy, Office of Science, Office of High Energy Physics. The United States Government retains and the publisher, by accepting the work for publication, acknowledges that the United States Government retains a non-exclusive, paid-up, irrevocable, world-wide license to publish or reproduce the published form of this work, or allow others to do so, for United States Government purposes. The Department of Energy will provide public access to these results of federally sponsored research in accordance with the DOE Public Access Plan (http://energy.gov/downloads/doe-public-access-plan).

The authors acknowledge the use of OpenAI ChatGPT (GPT-5.6 Sol) to assist with the preparation of figures and tables, manuscript proofreading, and the organisation of the presentation of existing circuit constructions into the Lemmas of Sec.~\ref{sec:primitives}.
The scientific constructions and results were developed by the authors.

\end{acknowledgments}

\appendix
\section{Generalised qudit unary iteration}
\label{app:address-ledger} 
 
Here,
we give the generalised unary iteration construction for arbitrary $b$.
Let $Q$ be the $b$-qudit plaquette-index register, with computational-basis states
\begin{equation}
|q\rangle_Q=|q_{b-1}\cdots q_0\rangle_Q,
\qquad q_k\in\{0,1\}.
\end{equation}
We consider one of the three SELECT passes, with $r=h_j$ as defined in Eq.~\eqref{eq:fixed-type-exponent},
to establish the arbitrary-$b$ construction, the per-pass qudit-Toffoli count,
and the peak unary-iteration ancilla requirement used in Proposition~\ref{prop:address}.
Let $p$ be a fixed classical prefix specifying the values assigned to the leading address bits $(q_{b-1},\ldots,q_k)$,
with
\begin{equation} 
p=p_{b-1}\cdots p_k, 
\end{equation} 
where the bit $p_\ell$ is the value against which $q_\ell$ is tested.
Define
\begin{equation} 
\delta_p(q) 
= 
\prod_{\ell=k}^{b-1} 
\left[ 
p_\ell q_\ell+(1-p_\ell)(1-q_\ell) 
\right]. 
\label{eq:partial-index-indicator}
\end{equation} 
Thus $\delta_p(q)=1$  when $q_\ell = p_\ell$, and $\delta_p(q)=0$ otherwise.
In the following, equalities between control variables denote the values held by the corresponding registers on a computational-basis branch.
While this prefix is used, a reusable work qudit holds
\begin{equation} 
c_p=r\delta_p(q). 
\label{eq:coherent-control}
\end{equation} 
Thus $c_p$ carries $r$ precisely on computational-basis branches whose address has prefix $p$, and carries $0$ otherwise.
When no leading index bits have been fixed, the product in Eq.~\eqref{eq:partial-index-indicator} is empty, so $\delta_{\emptyset}(q)=1$ and $c_{\emptyset}=r$.
The existing register holding $r$ therefore supplies the initial control, with no additional ancilla required.
The circuit recursively generates and recycles these coherent controls while the quantum plaquette-index register $Q$ remains unmeasured.
 
Suppose $c_p$ is available and the next address bit is $q_{k-1}$.
Let $p1$ and $p0$ denote the extensions of the prefix $p$ obtained by fixing $q_{k-1}$ to $1$ and $0$, respectively.
On a computational-basis state, one qudit Toffoli generates the next control
\begin{equation}
|q\rangle_Q|c_p\rangle|0\rangle
\longmapsto
|q\rangle_Q|c_p\rangle|c_pq_{k-1}\rangle.
\end{equation}
The work qudit therefore first carries $c_{p1}=c_pq_{k-1}$, the control for prefix $p1$.
Once the operations for all indices whose leading bits agree with $p1$ have been applied,
the Clifford update
\begin{equation} 
a\mapsto c_p-a 
\end{equation} 
changes the same qudit to 
\begin{equation} 
c_p-c_pq_{k-1}=c_p(1-q_{k-1}), 
\end{equation} 
after which the same work qudit carries the complementary value $c_{p0}=c_p(1-q_{k-1})$, the control for prefix $p0$.
Hence fixing a further index digit for each partial assignment requires one qudit Toffoli,
and the complementary value is obtained by the Clifford update of Lemma~\ref{lem:complementary-branch}.
 
The controls are generated recursively.
At a full $b$-digit value $x=x_{b-1}\cdots x_0$,
Eq.~\eqref{eq:coherent-control} gives $c_x=r\delta_x(q)$,
which controls the Clifford operation
\begin{equation} 
W_{x,j}^{\,r\delta_x(q)}. 
\end{equation} 
For each computational-basis index $q$,
one $x$ has $\delta_x(q)=1$,
so the pass applies $W_{q,j}^{r}$ at the selected plaquette and the identity elsewhere.
Since these updates preserve the relation \(c_p = r\delta_p(q)\) as successive leading index bits are fixed,
induction on the number of fixed index bits establishes Eq.~\eqref{eq:coherent-control} for every control generated in the unary iteration.

For each $k=1,\ldots,b$ there are $2^{b-k}$ assignments $p=p_{b-1}\cdots p_k$ from which the next control is generated using $q_{k-1}$,
at one qudit Toffoli each.
Summing over $k$ gives 
\begin{equation} 
1+2+\cdots+2^{b-1}=2^b-1=N_\square-1 
\label{eq:unary-internal-nodes} 
\end{equation} 
qudit Toffolis for a unary-iteration pass at fixed $j$.

The circuit proceeds in recursive compute--use--uncompute order.
Once the operations controlled by both complementary values derived from a temporary product have been applied,
the work qudit is erased by the measurement-based uncomputation procedure of Lemmas~\ref{lem:temporary-product} and~\ref{lem:complementary-branch} and can be reused.
At most $b$ unary-iteration ancilla qudits are therefore required simultaneously,
and the same ancillae are reused across the three type passes.

\section{Rotation-synthesis sensitivity and break-even analysis}
\label{app:prefactor}

For qutrits, rotation synthesis results exist~\cite{gustafson2025qutrit,kalra2025qutrit}.
However, for prime $d>3$,
no comparable embedded-rotation synthesis fit is available,
so we test the proxy of Sec.~\ref{sec:setup}
by keeping the qubit fit fixed and varying the logarithmic slope of the qudit cost (following Ref.~\cite{godwood2026diagonal}):
\begin{align}
\label{eq:prefactor-model}
C_R^{\rm qd}(\epsilon;a)
    &=a\log_2(1/\epsilon)+8.83,\nonumber\\
C_R^{\rm qb}(\epsilon)
    &=0.57\log_2(1/\epsilon)+8.83.
\end{align}
This one-parameter check varies only the logarithmic slope of the unknown $d>3$ qudit rotation-synthesis cost.

For the pure-gauge case of Table~\ref{tab:prime-results},
the continuous break-even slope follows directly from  $N_{\rm Toff}^{\rm qb}$,
$C_{\rm step}^{\rm qd}$, and $R_{\rm evo}^{\rm qd}$, i.e.,
\begin{equation}
\begin{aligned}
N_{\rm Toff}^{\rm qb}
&=q_W C_{\rm step}^{\rm qd}\\
&\quad+\frac{R_{\rm evo}^{\rm qd}}{4}
C_R^{\rm qd}\!\left(
\frac{\epsilon_{\rm syn}}{R_{\rm evo}^{\rm qd}};
a_\star^{\rm evo}\right).
\end{aligned}
\end{equation}
Hence
\begin{equation}
\label{eq:prefactor-break-even}
a_\star^{\rm evo}
=
\frac{\displaystyle
\frac{4\bigl(N_{\rm Toff}^{\rm qb}-q_W C_{\rm step}^{\rm qd}\bigr)}
{R_{\rm evo}^{\rm qd}}-8.83}
{\displaystyle\log_2\!\left(R_{\rm evo}^{\rm qd}/\epsilon_{\rm syn}\right)},
\end{equation}
and qudit cost is lower for $a<a_\star^{\rm evo}$.
Equation~\eqref{eq:prefactor-break-even} treats the qudit rotation-synthesis cost continuously.
In the resource model of Eq.~\eqref{eq:wR},
the corresponding per-rotation charge instead applies the integer ceiling to $C_R^{\rm qd}$ before conversion to Toffoli-equivalent units.
Restoring this ceiling changes the break-even crossing only slightly.

\begin{figure}[tb]
\centering
\includegraphics[width=0.85\columnwidth]{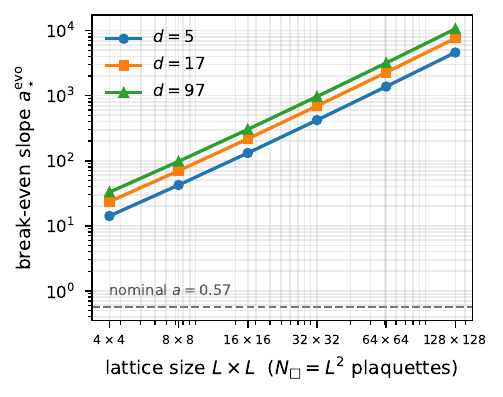}
\caption{\label{fig:prefactor}
Pure-gauge break-even slope $a_\star^{\rm evo}$ of Eq.~\eqref{eq:prefactor-break-even} versus lattice size $L\times L$, $N_\square=L^2$, for $d=5,17,97$.
The benchmark uses $\Gamma=K=t=1$, $\epsilon_{\rm sim}=10^{-3}$,
$\epsilon_{\rm syn}=\epsilon_{\rm sim}/2$, and $q_W$ from Eq.~\eqref{eq:qsp-degree}.
The horizontal line is the nominal slope $a=0.57$.
}
\end{figure}

Fig.~\ref{fig:prefactor} shows $a_\star^{\rm evo}$ versus lattice size for $d=5,17,97$.
At $(N_\square,d)=(1024,5)$, $a_\star^{\rm evo}$ is $\sim737$ times the slope $0.57$,
while at $(4096,97)$, it is $\sim5571$ times.

At fixed prime $d>3$, couplings, nonzero evolution time, and simulation error,
the structural qubit-to-qudit cost separation is $\Theta(N_\square)$ per query.
The qudit construction contains only $\Theta(\log N_\square)$ arbitrary rotations per query,
while the synthesis cost of each rotation contributes one further factor of $\log N_\square$ through the required accuracy.
The resulting break-even slope therefore scales as
\begin{equation}
a_\star^{\rm evo}
=
\Theta\!\left(
\frac{N_\square}{(\log N_\square)^2}
\right).
\end{equation}

\begin{table}[!htb]
\caption{\label{tab:matter-results}
Representative full-evolution costs with fixed-length Higgs matter
at prime $d>3$.
We use $\Gamma=K=\kappa=h=t=1$ and $\epsilon_{\rm sim}=10^{-3}$,
with the degree of Eq.~\eqref{eq:qsp-degree} and the error allocation of Eq.~\eqref{eq:error-allocation}
and the matter normalisation of Eq.~\eqref{eq:hm-lambda}.
The “qudit” and “qubit” columns give the complete logical non-Clifford counts in Toffolis under the
compilation and rotation-synthesis model of Sec.~\ref{sec:setup}.
The columns ``qb/qd'' and ``reg.'' give the ratios of qubit to qudit cost and logical-register size, respectively.
}
\centering
\begin{ruledtabular}
\begin{tabular}{cccccc}
$L\times L$ & $d$ & qudit & qubit & qb/qd & reg.\\
\colrule
$8\times8$ & $5$ & $\sci{1.73}{6}$ & $\sci{2.53}{7}$ & $14.7$ & $2.88$ \\
$32\times32$ & $5$ & $\sci{3.14}{8}$ & $\sci{6.33}{9}$ & $20.1$ & $2.99$ \\
$32\times32$ & $17$ & $\sci{3.14}{8}$ & $\sci{1.03}{10}$ & $32.8$ & $4.97$ \\
$32\times32$ & $37$ & $\sci{3.14}{8}$ & $\sci{1.23}{10}$ & $39.2$ & $5.96$ \\
$64\times64$ & $97$ & $\sci{4.89}{9}$ & $\sci{2.28}{11}$ & $46.7$ & $6.99$ \\

\end{tabular}
\end{ruledtabular}
\end{table}

\section{Matter circuit details}
\label{app:higgs-matter-circuits}

This appendix supplies the circuit details for the matter results of Sec.~\ref{sec:higgs-matter}.
The Hamiltonian terms are
\begin{equation}
\begin{array}{c|ccc}
 & \xi=0 & \xi=1 & \xi=2 \\ \hline
c=0 & X_{\ell_1} & X_{\ell_4} & B_x \\
c=1 & C_{x,1} & C_{x,2} & X_x^{(m)}
\end{array},
\end{equation}
where $c=0$ and $c=1$ label the gauge and matter terms, respectively.
The sign register $s$ selects each word or its adjoint through $g(s)=1-2s$,
as in Eq.~\eqref{eq:sign-value}.
The corresponding LCU coefficients are
\begin{equation}
\alpha_{c\xi}
=
\begin{pmatrix}
\Gamma & \Gamma & K\\
\kappa & \kappa & h
\end{pmatrix}_{c\xi},
\qquad
\lambda_\square=4\Gamma+2K+4\kappa+2h.
\label{eq:hm-app-coefficients}
\end{equation}

\subsection{Qudit construction}

The local qudit PREPARE can be written as
\begin{equation}
|G_{\rm hm}^{\rm qd}\rangle
=
\sum_{c=0}^{1}\sum_{\xi=0}^{2}\sum_{s=0}^{1}
\sqrt{\frac{\alpha_{c\xi}}{\lambda_\square}}\,
|c,\xi,s\rangle .
\label{eq:hm-qd-prep-state}
\end{equation}
The two terms with $\xi=0,1$ have the same coefficient for a fixed value of $c$,
while the $\xi=2$ term has an independent coefficient.
It is therefore convenient to first prepare the two binary-valued registers $c$ and $r$ in the state whose coefficient matrix is
\begin{equation}
M=
\begin{pmatrix}
2\sqrt{\Gamma/\lambda_\square}
&
\sqrt{2K/\lambda_\square}
\\[2pt]
2\sqrt{\kappa/\lambda_\square}
&
\sqrt{2h/\lambda_\square}
\end{pmatrix},
\qquad
\lVert M\rVert_{\rm F}=1.
\label{eq:hm-schmidt-matrix}
\end{equation}
Thus the intermediate state is
\begin{equation}
\sum_{c,r=0}^{1}M_{cr}|c,r\rangle .
\label{eq:hm-schmidt-state}
\end{equation}
Since $M$ is a real $2\times2$ matrix,
its singular-value decomposition gives
\begin{equation}
M=O_c
\begin{pmatrix}
s_0&0\\
0&s_1
\end{pmatrix}
O_r^{T},
\qquad
s_0^2+s_1^2=1,
\label{eq:hm-real-svd}
\end{equation}
with $O_c$ and $O_r$ real orthogonal matrices.
The state $s_0|00\rangle+s_1|11\rangle$ is prepared with one embedded rotation and a CSUM gate,
after which the two single-register transformations $O_c$ and $O_r$ require one further embedded rotation each,
up to Clifford permutations and phases.
Equation~\eqref{eq:hm-schmidt-state} therefore requires three embedded rotations.

We next identify the binary register $r$ with the type register by the Clifford map
\begin{equation}
r\longmapsto \xi=2r.
\end{equation}
Before the final type preparation,
the two values are consequently $\xi=0$ and $\xi=2$.
An embedded $R_Y^{(0,1)}(\pi/2)$ on the type register divides the $\xi=0$ amplitude equally between $\xi=0$ and $\xi=1$
and leaves the $\xi=2$ component unchanged.
Finally, $R_{Y,s}^{(0,1)}(\pi/2)$ prepares the sign register with equal amplitudes.
For $\xi=0,1$ the amplitude of each $(c,\xi,s)$ branch is then
\begin{equation}
\frac{1}{2}M_{c0}
=
\begin{cases}
\sqrt{\Gamma/\lambda_\square},&c=0,\\
\sqrt{\kappa/\lambda_\square},&c=1,
\end{cases}
\end{equation}
while for $\xi=2$ it is
\begin{equation}
\frac{1}{\sqrt2}M_{c1}
=
\begin{cases}
\sqrt{K/\lambda_\square},&c=0,\\
\sqrt{h/\lambda_\square},&c=1.
\end{cases}
\end{equation}
This gives Eq.~\eqref{eq:hm-qd-prep-state}.
The local matter PREPARE therefore uses five embedded rotations.
Together with the $b$ rotations used to prepare the uniform plaquette index,
one application of $\PREP_{\rm hm}^{\rm qd}$ uses $b+5$ embedded rotations.

The type selection is unchanged from Sec.~\ref{sec:qudit-be},
where two qudit Toffolis form
\begin{equation}
u=g\xi,\qquad v=g\xi^2
\end{equation}
and Lemma~\ref{lem:type-indicators} gives
\begin{equation}
h_j=g f_j(\xi)=g\delta_{j,\xi}.
\label{eq:hm-app-hj}
\end{equation}
The selected generalised-Pauli words use the Clifford operations of Sec.~\ref{sec:local}.
The only structural change is to append the binary gauge--matter label $c$ to the $b$-digit plaquette index.
Each fixed-$j$ pass therefore runs over $2N_\square$ values of $(c,x)$,
requiring
\begin{equation}
2N_\square-1
\end{equation}
qudit Toffolis by Appendix~\ref{app:address-ledger}.
The two products $u$ and $v$ are shared by all three type passes, giving
\begin{equation}
C_{\rm BE}^{\rm qd}
=
2+3(2N_\square-1)
=
6N_\square-1,
\label{eq:hm-app-qd-be}
\end{equation}
as quoted in Eq.~\eqref{eq:hm-qudit-query}.

For the controlled query, Sec.~\ref{sec:hermitian-query} forms
\begin{equation}
a=c_{\mathrm{QSP}}g
\end{equation}
with one qudit Toffoli and replaces $g$ by $a$ in the same type-selection construction.
The three unary-iteration passes are otherwise unchanged, so
\begin{equation}
C_{\mathcal C(U)}^{\rm qd}
=
3+3(2N_\square-1)
=
6N_\square.
\label{eq:hm-app-qd-controlled-query}
\end{equation}
The sign-label Hermitian extension of Sec.~\ref{sec:hermitian-query} also applies unchanged
and introduces no additional non-Clifford gate once $a$ is available.

It remains to modify the index-register zero-state reflection.
The index register now contains the $b$ plaquette-index qudits together with $c$, $\xi$, and $s$.
The plaquette-index registers, $c$, and $s$ are binary-valued,
and their zero indicators are obtained by the Clifford map $q\mapsto1-q$.
The type register requires a separate treatment
because the reflection is applied after $\PREP_{\rm hm}^{\rm qd\dagger}$,
and the inverse PREPARE does not leave the type register confined to $\{0,1,2\}$.

Propagating the populated values $\xi=0,1,2$ through the inverse local PREPARE gives the type values
\begin{equation}
\mathcal T
=
\{0,\pm1,\pm2^{-1}\}
\subset\mathbb F_d ,
\label{eq:hm-reachable-type}
\end{equation}
where all elements are understood modulo $d$.
The pure-gauge indicator $z_\xi$ of Sec.~\ref{sec:signal-reflection} is not generally zero on the additional nonzero type values.
We therefore use the polynomial
\begin{equation}
z_{\mathcal T}(\xi)
=
(1-\xi^2)(1-4\xi^2),
\label{eq:hm-zero-indicator}
\end{equation}
where
\begin{equation}
z_{\mathcal T}(0)=1,
\qquad
z_{\mathcal T}(\pm1)=
z_{\mathcal T}(\pm2^{-1})=0,
\end{equation}
and hence is an indicator for $\xi=0$ on every type value on which the reflection is required.
For $d=3$, the elements $\pm2^{-1}$ coincide with $\mp1$,
and the same polynomial remains exact.
We use Eq.~\eqref{eq:hm-zero-indicator} for all odd prime $d$.

The indicator can be computed with two qudit Toffolis.
A Clifford $\CSUM$ first makes a copy of $\xi$,
after which one qudit Toffoli computes $\xi^2$ into a clean work qudit.
A further Clifford copy and Clifford update produce $1-\xi^2$ and $1-4\xi^2$,
and a second qudit Toffoli computes their product into the zero-indicator register.
The temporary products are erased by the measurement-based uncomputation procedure of Lemma~\ref{lem:temporary-product}.

Apart from $z_{\mathcal T}$, the controlled reflection is the construction of Sec.~\ref{sec:signal-reflection}.
The $b+3$ matter index-register zero indicators $z_1,\ldots,z_{b+3}$, together with $c_{\mathrm{QSP}}$, give
\begin{equation}
f_0
=
c_{\mathrm{QSP}}\prod_{j=1}^{b+3}z_j .
\label{eq:hm-app-qd-reflection-flag}
\end{equation}
There are $b+4$ binary-valued factors in Eq.~\eqref{eq:hm-app-qd-reflection-flag},
so the partial-product chain requires $b+3$ qudit Toffolis.
As in Sec.~\ref{sec:signal-reflection}, the Clifford update
\begin{equation}
f=c_{\mathrm{QSP}}-f_0
\end{equation}
selects the complement of the index-register zero state on the active $c_{\mathrm{QSP}}=1$ branch.
We use one embedded rotation to implement the relative minus sign, and the Clifford update is then reversed.
The partial products are erased in reverse order by the measurement-based uncomputation described in Sec.~\ref{sec:signal-reflection}.
Including the two Toffolis used for $z_{\mathcal T}(\xi)$ gives
\begin{equation}
C_{c_{\mathrm{QSP}}\mathcal R}^{\rm qd}
=
b+5,
\qquad
R_{c_{\mathrm{QSP}}\mathcal R}^{\rm qd}=1.
\label{eq:hm-app-qd-reflection-cost}
\end{equation}

PREPARE and PREPARE$^\dagger$ contribute $2(b+5)$ embedded rotations,
the controlled reflection contributes one, and the QSP layer contributes two phase rotations, giving
\begin{equation}
R_{\rm step}^{\rm qd}=2b+13.
\end{equation}
Combining Eqs.~\eqref{eq:hm-app-qd-controlled-query} and \eqref{eq:hm-app-qd-reflection-cost} gives
\begin{equation}
C_{\rm step}^{\rm qd}
=
6N_\square+b+5.
\label{eq:hm-app-qd-step}
\end{equation}

The direct query uses $3N_\square$ physical qudits ($2N_\square$ link and $N_\square$ site qudits),
$b+3$ index-register qudits, at most $b+1$ unary-iteration work qudits,
and the three registers $(g,u,v)$, giving
\begin{equation}
n_{\rm BE}^{\rm qd}
=
3N_\square+2b+7
\end{equation}
for the direct query.
The controlled construction adds the QSP ancilla $c_{\mathrm{QSP}}$ and the controlled-exponent work qudit $a$.
The idle unary-iteration ancillae are reused for the reflection, with no additional allocation, giving
\begin{equation}
n_{\rm log}^{\rm qd}
=
3N_\square+2b+9.
\label{eq:hm-app-qd-ancilla}
\end{equation}

\subsection{Qubit construction}

We introduce the matter index-register labels $(c,\sigma,\mu,s)$,
which add the binary gauge--matter label $c$
to the pure-gauge labels of Sec.~\ref{sec:qb-labels}
\begin{equation}
\begin{array}{c|cc}
 & \sigma=0 & \sigma=1 \\ \hline
c=0 & X_{\ell_\mu} & B_x \\
c=1 & C_{x,\mu} & X_x^{(m)} .
\end{array}
\label{eq:hm-qb-label-table}
\end{equation}
Here $\mu=0,1$ selects the two outgoing directions when $\sigma=0$,
and $s$ selects the operator or its adjoint.

The same matrix $M$ of Eq.~\eqref{eq:hm-schmidt-matrix} prepares the coefficients of the $(c,\sigma)$ register,
\begin{equation}
|G_{\rm hm}^{\rm qb}\rangle
=
\sum_{c,\sigma=0}^{1}M_{c\sigma}|c,\sigma\rangle .
\label{eq:hm-qb-csigma-state}
\end{equation}
Preparing $\mu$ and $s$ in $|+\rangle$ then gives amplitude $\frac12M_{c\sigma}$
to each populated $(c,\sigma,\mu,s)$ state.
Explicitly, these amplitudes are
\begin{align}
(c,\sigma)=(0,0):&\quad
\sqrt{\Gamma/\lambda_\square},
\notag\\
(c,\sigma)=(0,1):&\quad
\sqrt{K/(2\lambda_\square)},
\notag\\
(c,\sigma)=(1,0):&\quad
\sqrt{\kappa/\lambda_\square},
\notag\\
(c,\sigma)=(1,1):&\quad
\sqrt{h/(2\lambda_\square)}.
\label{eq:hm-qb-branch-amplitudes}
\end{align}
The two values of $\mu$ in the second and fourth lines restore the weights $K$ and $h$, respectively.
The real two-qubit state in Eq.~\eqref{eq:hm-qb-csigma-state} is prepared from the singular-value decomposition of $M$
with three single-qubit rotations and Clifford gates.
The $\mu$ and $s$ registers require only Hadamards.
Thus PREPARE and PREPARE$^\dagger$ contribute six rotations to one block-encoding query.

For SELECT, let $f_x$ be the plaquette unary-iteration indicator of Sec.~\ref{sec:qb-labels} and define
\begin{align}
u&=f_x\wedge\sigma,
&
\rho&=f_x\oplus u
      =f_x\wedge\bar\sigma ,
\notag\\
m&=u\wedge c,
&
p&=\rho\wedge c,
\notag\\
r_\mu&=\rho\wedge\mu .
\label{eq:hm-controls-first}
\end{align}
On the active unary-iteration index, $u$ selects the $\sigma=1$ sector and $\rho$ the $\sigma=0$ sector
while $m$ selects the onsite-matter term and $p$ the hopping term.
The direction control $r_\mu$ selects the second outgoing direction on the $\sigma=0$ branches.
These controls give
\begin{align}
q_X&=(\rho\oplus p)\oplus m,
\notag\\
q_Z&=(u\oplus m)\oplus p.
\label{eq:hm-controls}
\end{align}
For $f_x=1$, their support is
\begin{equation}
(q_X,q_Z)=
\begin{cases}
(1,0),&(c,\sigma)\in\{(0,0),(1,1)\},\\
(0,1),&(c,\sigma)\in\{(0,1),(1,0)\}.
\end{cases}
\label{eq:hm-control-table}
\end{equation}
By Eq.~\eqref{eq:hm-qb-label-table}, $(c,\sigma)=(0,0),(1,1)$ are the electric and onsite-matter branches,
whereas $(0,1),(1,0)$ are the plaquette and hopping branches, respectively.
Thus $q_X=1$ precisely on the two modular-shift branches and $q_Z=1$ precisely on the two diagonal phase-kickback branches.

The controls $u,m,p,r_\mu$ require four temporary logical ANDs,
while $\rho,q_X,q_Z$ are obtained with CNOTs.
The shift and diagonal operations are performed successively,
using one further temporary AND for $q_X\wedge s$ and one for $q_Z\wedge s$.
The resulting six temporary logical AND computations per plaquette are erased by the measurement-based uncomputation described in Sec.~\ref{sec:qb-labels}.

First, $r_\mu$ controls direction selection for both the electric and hopping branches ($\sigma=0$).
Two banks of controlled-SWAPs, conditioned on $r_\mu$, act on the two outgoing link registers and the two neighbouring matter registers.
They place the selected link in the $\ell_1$ register position and, on the hopping branch,
the matter register at $x+\hat\mu$ in a fixed position.
The banks are applied before the relevant arithmetic or phase circuit and reversed afterwards.
For two $m_q$-qubit register SWAPs and their inverses, the cost is
\begin{equation}
4m_q
\end{equation}
Toffolis.

The $q_X=1$ branches both use the modular-adder circuit of Sec.~\ref{sec:qb-electric}.
On the electric branch, the direction controlled-SWAPs have already placed the selected link in the modular-adder position.
On the onsite-matter branch, an $m$-controlled register SWAP between that position and the matter register at $x$
is applied before the modular shift and reversed afterwards, adding
\begin{equation}
2m_q
\end{equation}
Toffolis.
We use the signed shift-register preparation of Sec.~\ref{sec:qb-electric},
with $q_X$ replacing the pure-gauge electric control.
The modular-adder cost remains
\begin{equation}
\frac72m_q .
\label{eq:hm-qb-madd-cost}
\end{equation}

The $q_Z=1$ branches, $B_x$ and $C_{x,\mu}$, use the four-register phase-kickback circuit of Sec.~\ref{sec:qb-magnetic}.
Denote the four register positions entering that circuit by $(A,B,C,D)$,
for which the applied phase is proportional to
\begin{equation}
A+B-C-D.
\label{eq:hm-four-register-phase}
\end{equation}
On the plaquette branch these positions contain the four link variables of Eq.~\eqref{eq:plaquette}.
On the hopping branch, the direction controlled-SWAPs have already placed the selected link and neighbouring matter register in fixed positions.
Three further controlled register-SWAP banks, conditioned on $p$, place
\begin{equation}
(A,B,C,D)
=
(q_{x,\mu},q^{(m)}_{x+\hat\mu},q^{(m)}_x,0),
\label{eq:hm-hopping-registers}
\end{equation}
where the final $m_q$-qubit register is initially zero.
Equation \eqref{eq:hm-four-register-phase} then becomes
\begin{equation}
q_{x,\mu}+q^{(m)}_{x+\hat\mu}-q^{(m)}_x,
\end{equation}
which is precisely the exponent of the hopping operator $C_{x,\mu}$.
The three controlled-SWAP banks and their inverses cost
\begin{equation}
6m_q
\end{equation}
Toffolis.

The adjoint of either diagonal term uses the controlled-SWAP pattern of Eq.~\eqref{eq:flux-sign-swap}.
Conditioned on $q_Z\wedge s$, we SWAP
\begin{equation}
A\leftrightarrow C,
\qquad
B\leftrightarrow D,
\end{equation}
before the phase-gradient additions and reverse the controlled-SWAPs afterwards.
Since
\begin{equation}
A+B-C-D
\longmapsto
C+D-A-B
=
-(A+B-C-D),
\end{equation}
the same circuit implements both a diagonal word and its adjoint.
The two controlled register SWAPs and their inverses cost
\begin{equation}
4m_q
\end{equation}
Toffolis.
The four controlled modular additions and subtractions into the phase-gradient state $|\mathrm{PG}_d\rangle$ are those of Sec.~\ref{sec:qb-magnetic}
and cost
\begin{equation}
20m_q
\end{equation}
Toffolis.
Phase kickback restores $|\mathrm{PG}_d\rangle$ after each use,
so it is reused for both branches throughout the simulation, as in Sec.~\ref{sec:qb-magnetic}.

Per plaquette, the modular adder contributes $7m_q/2$ and the phase-kickback additions/subtractions $20m_q$,
while the direction, onsite, hopping-placement, and adjoint-selection controlled-SWAPs contribute $4m_q$, $2m_q$, $6m_q$, and $4m_q$, respectively.
Their sum is
\begin{equation}
\frac72m_q
+20m_q
+(4+2+6+4)m_q
=
\frac{79}{2}m_q
\label{eq:hm-qb-arithmetic-cost}
\end{equation}
expected Toffoli units.
Adding $N_\square-1$ plaquette unary-iteration Toffolis, $6N_\square$ temporary-AND computations,
and the arithmetic/SWAP cost of Eq.~\eqref{eq:hm-qb-arithmetic-cost} at each plaquette gives
\begin{align}
C_{\rm BE}^{\rm qb}
&=
(N_\square-1)
+6N_\square
+\frac{79}{2}m_qN_\square
\notag\\
&=
\left(\frac{79}{2}m_q+7\right)N_\square-1.
\label{eq:hm-qb-be-app}
\end{align}

The controlled query uses the qubit construction of Sec.~\ref{sec:hermitian-query},
with $c_{\mathrm{QSP}}$ included at the top of unary iteration so every $f_x$ vanishes when $c_{\mathrm{QSP}}=0$.
The Toffoli count is unchanged:
\begin{equation}
C_{\mathcal C(U)}^{\rm qb}
=
\left(\frac{79}{2}m_q+7\right)N_\square-1 .
\label{eq:hm-qb-controlled-query-app}
\end{equation}

Relative to Sec.~\ref{sec:signal-reflection}, the matter qubit index register adds the binary label $c$.
The controlled reflection therefore has one additional zero-indicator factor and requires
\begin{equation}
C_{c_{\mathrm{QSP}}\mathcal R}^{\rm qb}=b+4
\label{eq:hm-qb-reflection-app}
\end{equation}
temporary logical ANDs.
These are erased at zero $T$ cost by the measurement-based uncomputation described in Sec.~\ref{sec:signal-reflection}.

Combining Eqs.~\eqref{eq:hm-qb-controlled-query-app} and \eqref{eq:hm-qb-reflection-app} gives
\begin{equation}
C_{\rm step}^{\rm qb}
=
\left(\frac{79}{2}m_q+7\right)N_\square+b+3.
\label{eq:hm-qb-step-app}
\end{equation}
PREPARE and PREPARE$^\dagger$ contribute six single-qubit rotations,
and the QSP layer contributes a further two phase rotations,
so
\begin{equation}
R_{\rm step}^{\rm qb}=8.
\end{equation}

Finally, the physical system contains $2N_\square$ link registers and $N_\square$ matter registers,
each of width $m_q$.
Relative to the pure-gauge allocation of Eq.~\eqref{eq:qubit-be},
the matter construction adds the $N_\square m_q$ site qubits,
the label $c$,
one additional temporary control,
and one clean $m_q$-qubit register required by Eq.~\eqref{eq:hm-hopping-registers}.
The direct block encoding therefore uses
\begin{equation}
n_{\rm BE}^{\rm qb}
=
3N_\square m_q+2b+5m_q+9.
\label{eq:hm-qb-ancilla-direct}
\end{equation}
The $b+4$ cleaned controlled-query work bits are reused for the controlled index-register zero-state reflection.
For a controlled QSP layer we additionally require only the QSP ancilla $c_{\mathrm{QSP}}$
and the unary-iteration enable work bit.
The resulting logical-register count is
\begin{equation}
n_{\rm log}^{\rm qb}
=
3N_\square m_q+2b+5m_q+11,
\label{eq:hm-qb-ancilla}
\end{equation}
which is the value used in Sec.~\ref{sec:higgs-matter}.

\bibliographystyle{apsrev4-2}
\bibliography{refs}

\end{document}